\documentclass[%
 reprint,
 amsmath,amssymb,
 aps,
 pra,
 floatfix,
]{revtex4-2}

\usepackage{graphicx}
\usepackage{dcolumn}
\usepackage{bm}
\usepackage{amsmath}
\usepackage{amssymb}

\DeclareMathOperator{\sech}{sech}
\begin{document}

\title{Modulation-Instability-Guided Numerical Excitation of Vector Akhmediev and Superregular Breathers in the Coupled Sasa–Satsuma System}

\author{Tongtong Lin}
\author{Huanhe Dong}
\author{Yong Zhang}%
 \email{zhangyong039@sdust.edu.cn}
\affiliation{%
 College of Mathematics and Systems Science,\\ Shandong University of Science and Technology, Qingdao, 266590, China.
}%





\begin{abstract}
In this paper, we investigate the numerical excitation of vector Akhmediev breathers (ABs) and superregular breathers (SRBs) in the coupled Sasa--Satsuma system on plane-wave backgrounds with unequal, nonzero carrier wavenumbers. Starting from the characteristic-root equation, we map the admissible AB branches and group them by the structural equivalence of their component intensity profiles. For quasi-AB branches, we derive a relation between modulation-instability gain and group-velocity difference that identifies the branch pairs able to form SRBs through nonlinear superposition. Direct simulations from weak periodic and localized perturbations generate the selected AB and SRB structures. AB positions are determined by asymptotic matching of the unstable growing mode, whereas SRB positions are obtained by a fixed multi-window amplitude registration for each reference solution. Comparisons with Darboux-transformation solutions at common physical coordinates, supplemented by component-wise root-mean-square errors, quantify the agreement over specified windows. These results connect the modulation-instability spectrum of the coupled higher-order system with the numerical generation of distinct vector-breather dynamics.
\end{abstract}

\maketitle


\section{Introduction}
The nonlinear Schrödinger (NLS) equation describes optical-soliton propagation in Kerr media \cite{42Por}. Ultrashort optical pulses require higher-order models that retain third-order dispersion, self-steepening and stimulated Raman scattering \cite{43Ank}. The Sasa–Satsuma (SS) equation contains higher-order dispersion and self-steepening and describes ultrashort-pulse propagation \cite{44Wri,45Cer}. Its scalar form describes a single polarization component. Here we use the focusing coupled Sasa–Satsuma (CSS) equation for two coupled polarization components \cite{46Agr,47Por},
\begin{equation}
	\label{function}
	q_{i,t}+q_{i,xxx}+6 \left(q_i\sum_{j=1}^{2}|q_j|^2\right)_x-3 q_i\left(\sum_{j=1}^{2}|q_j|^2\right)_x=0,
\end{equation}
where $q_i (i,j=1,2)$ are the two field components.

Within this vector higher-order framework, continuous-wave backgrounds support a range of nonlinear coherent structures born of modulation instability (MI). The phenomenon dates to the 1960s; it appears as the Benjamin--Feir instability in hydrodynamics \cite{49Ben} and as the Bespalov--Talanov instability in nonlinear optics \cite{48Bes}. It is intimately related to the Akhmediev-breather (AB) solution, which is spatially periodic and temporally localized \cite{50NN,51Akh,52VEZ}, and to the Kuznetsov--Ma (KM) breather, which is localized in space and periodic in time \cite{51Akh,53Kuz,54Ma}. ABs are of particular interest here because they follow directly from MI of a continuous-wave background. In vector systems, multiple MI branches can coexist at the same modulation frequency and support distinct breather patterns \cite{56Che,57Chen}. An eigenvector-based perturbation scheme has recently demonstrated selective numerical excitation of vector ABs in the Manakov system \cite{Qin2026}. Beyond individual breather solutions, nonlinear superposition of fundamental breathers yields bound states \cite{59Xu}, periodic interference patterns \cite{61Liu}, resonant vector breather solutions \cite{62Gel,63Aga}, and superregular-breather (SRB) solutions \cite{60Zak}.

SRBs exhibit a distinctive evolution: a small localized perturbation of a continuous-wave background develops into a pair of quasi-ABs with different group velocities \cite{60Zak}. They describe the nonlinear stage of MI initiated by an infinitesimal localized perturbation \cite{60Zak,64Gel,65Kib} and have been observed in optical and hydrodynamic experiments \cite{65Kib}.

Recently, Liu et al. have constructed AB existence diagrams and demonstrated single- and two-component numerical excitations in vector models with self-steepening \cite{69Wang}. Zhao et al. conducted a closely related analysis of vector ABs in degenerate and nondegenerate coupled Sasa--Satsuma backgrounds, including the unequal nonzero-wavenumber regime \cite{Lan2026}. The present work addresses the complementary excitation problem: it classifies structurally equivalent branches in the unequal, nonzero-wavenumber regime, derives the SRB branch-pair criterion from MI gain and group-velocity difference, and quantifies numerical excitation against Darboux-transformation references. In coupled NLS and long-short-wave systems, localized perturbations can excite SRBs and the resulting breathers are associated with MI-gain branches \cite{22PhysRevLett,70Li}.

We study the CSS equation with unequal, nonzero background wavenumbers. The characteristic-root analysis maps the AB branches and their structural-equivalence classes in parameter space. The MI gain and group-velocity difference select branch combinations that yield SRBs. Numerical evolutions from plane-wave backgrounds with periodic or localized perturbations produce the corresponding AB and SRB structures. Spatiotemporal alignment is obtained through asymptotic growing-mode matching for ABs and multi-window amplitude least-squares registration for SRBs. Comparisons with Darboux-transformation (DT) references are quantified using component-wise amplitude root-mean-square errors (RMSEs) over specified comparison regions.

\section{Exact Solutions and MI Growth Rate}
In this section, we derive exact solutions of the two-component SS equation  \eqref{function} and analyze their MI. The exact solutions are obtained by means of the DT, and the corresponding MI growth rate is given in closed form.

The Lax Pair of two-component CSS equation \eqref{function} is given by
\begin{align}
	\label{lax}
	\bm{U}&=\mathrm{i} \lambda \left(\sigma_3+\bm{I}_5\right)+\bm{Q}_0,\\\nonumber
	\bm{V}&=4 \mathrm{i} \lambda^3 \left(\sigma_3+\bm{I}_5\right)+4 \lambda^2 \bm{Q}_0+\bm{V}_1 \lambda+\bm{V}_0,
\end{align}
where
\begin{align*}
	\bm{Q}_0&=\begin{bmatrix}
		0&\mathrm{i} q_1^*&\mathrm{i} q_1&\mathrm{i} q_2^*&\mathrm{i} q_2\\
		\mathrm{i} q_1&0&0&0&0\\
		\mathrm{i} q_1^*&0&0&0&0\\
		\mathrm{i} q_2&0&0&0&0\\
		\mathrm{i}q_2^*&0&0&0&0
	\end{bmatrix},\,\,\, \sigma_3=\begin{bmatrix}
		1&0&0&0&0\\
		0&-1&0&0&0\\
		0&0&-1&0&0\\
		0&0&0&-1&0\\
		0&0&0&0&-1\\
	\end{bmatrix},\\
	\bm{V}_1&=2 \mathrm{i} \left(\sigma_3\left(\bm{Q}_0^2-\bm{Q}_{0,x}\right)+\left(b_1^2+b_2^2\right)\bm{I}_5\right),\\
	\bm{V}_0&=\bm{Q}_{0,x}\bm{Q}_0-\bm{Q}_0\bm{Q}_{0,x}+2\bm{Q}_0^3-\bm{Q}_{0,xxx},
\end{align*}
and $\bm{I}_5$ is a $5 \times 5$ identity matrix. While $q^*$ is the conjugate of the potential function $q$ and $b_1$ and $b_2$ are the background wavenumbers of the two components. 

Based on the DT in Appendix \eqref{A}, we have an intermediate solution for the first-order DT 
{\small\begin{equation}
	q_{1i}=q_{0i}\left(1-\frac{4\mathrm{i}\lambda_i
		\left(
		(e^\tau+e^{-\mathrm{i}\Lambda})A_{+}^{(i)}(\chi)
		+(e^{-\tau}+e^{\mathrm{i}\Lambda})A_{+}^{(i)}(\hat{\chi})
		\right)}{B(\chi)e^\tau+C(\chi)e^{-\mathrm{i}\Lambda}
		+C(\chi^*)e^{\mathrm{i}\Lambda}+B(\hat{\chi})e^{-\tau}}\right),
\end{equation}}
where $A_{\pm}^{(i)}(\chi)=\frac{1}{\chi\pm b_i},\,\,\, i=1,2$, and
\begin{align}
	\label{beijingjie}
	q_{0i}&=a_i\exp\left[\mathrm{i}\,b_i\left(x+\left(b_i^2-6 (a_1^2+a_2^2)\right)t\right)\right],\\\nonumber
	\tau&=2 \gamma\left((x-x_{0})-V_g (t-t_0)\right),\\\nonumber
	\Lambda&=\omega\left((x-x_{0})-V_p (t-t_0)\right),\\\nonumber
	B(\chi)&=1+\sum_{i=1}^{2}\frac{a_i^2}{(\chi+b_i)(\chi^*+b_i)}+\sum_{i=1}^{2}\frac{a_i^2}{(\chi-b_i)(\chi^*-b_i)},\\\nonumber
	C(\chi)&=1+\sum_{i=1}^{2}\frac{a_i^2}{(\chi+b_i)(\hat{\chi}^*+b_i)}+\sum_{i=1}^{2}\frac{a_i^2}{(\chi-b_i)(\hat{\chi}^*-b_i)}.
\end{align}

$\chi$ is the root of the following characteristic equation
\begin{equation}
	\label{tezhengfangcheng}
	\left(\chi^2-b_1^2\right)\left(\chi^2-b_2^2\right)\left(\chi-2 \lambda-\frac{2 a_1^2\chi}{\chi^2-b_1^2}-\frac{2 a_2^2\chi}{\chi^2-b_2^2}\right)=0,
\end{equation}
$\hat{\chi}=\chi+\alpha$ and $\alpha=\omega+2 \mathrm{i} \gamma$. If $\gamma=0$, we have obtained ABs, otherwise we have quasi-ABs \cite{22PhysRevLett}. We write $\chi=\chi_r+\mathrm{i}\chi_i$ and $\lambda=\lambda_r+\mathrm{i}\lambda_i$.

Based on the characteristic equation \eqref{tezhengfangcheng}, the spectrum curve can be expressed as
\begin{equation}
	\lambda=\frac{1}{2}\left(\chi-\sum_{i=1}^{2}\frac{a_i^2}{\chi+b_i}-\sum_{i=1}^{2}\frac{a_i^2}{\chi-b_i}\right).
\end{equation}
Meanwhile, the first-order solution from the second DT is given in Appendix \eqref{A}.

The group velocity $V_g$ and phase velocity $V_p$ of solutions are
\begin{align}
	\label{vg}
	V_g=&\gamma(6  \chi_i+4 \gamma)+6(a_1^2+a_2^2)+3(\chi_i^2-\chi_r^2)\\\nonumber&-6 \chi_r \omega-3 \omega^2
	-\frac{6 \chi_i \chi_r \omega+3 \chi_i \omega^2}{2 \gamma},\\\nonumber
	V_p=&-\omega (3 \chi_r-\omega)+6(a_1^2+a_2^2)+3(\chi_i^2-\chi_r^2)\\\nonumber&+12 \chi_i \gamma+12 \gamma^2+\frac{12 \chi_i \chi_r \gamma+12 \chi_r \gamma^2}{\omega}\nonumber.
\end{align}		
Equation \eqref{vg} contains an explicit $1/\gamma$ term and applies as written for \(\gamma\neq0\). The AB growth rate is obtained from the \(\gamma\to0\) limit of \(2\gamma|V_g(\chi)|\). In this limit, the solution is localized in \(t\) and periodic in \(x\) with period \(2\pi/\omega\), and
\begin{equation}
	\mathcal{G}_{\mathrm{AB}}
	=\left|6\chi_i\chi_r\omega+3\chi_i\omega^2\right|_{\gamma=0}
	=\lim_{\gamma\to0}2\gamma\left|V_g(\chi)\right|.
\end{equation}
Thus ABs correspond to \(\gamma=0\), with the growth rate defined by the above limit, whereas SRBs correspond to finite \(\gamma\), where MI has a finite modulation width.

\section{Spectral Analysis} 
In this section, we classify eigenvalues by the number of admissible branch pairs and by structural equivalence. The resulting regions determine the AB and SRB branch structure.

The degree of Eq.  \eqref{tezhengfangcheng} depends on the background wavenumbers. For $|b_1|=|b_2|\neq0$, it reduces to the cubic equation of the scalar SS system. For $b_1=0$, it becomes quartic. The generic case $|b_1|\neq|b_2|$ with $b_1b_2\neq0$ retains a quintic equation and is the focus of this work.

ABs, quasi-ABs and SRBs require two roots $\chi$ and $\hat{\chi}$ associated with one spectral parameter $\lambda$. Imposing $\lambda(\chi)=\lambda(\hat{\chi})$ and setting $K=\chi\hat{\chi}$ gives
\begin{equation}
	\label{KKK}
	K^4+s_1K^3+s_2K^2+s_3K+s_4=0,
\end{equation}
where
\begin{align*}
	c_1&=b_1^2(b_1^2-\alpha^2),\quad
	c_2=b_2^2(b_2^2-\alpha^2),\\
	s_{1}&=-2(b_1^2+b_2^2)+2\left(a_1^2+a_2^2\right),\\
	s_{2}&=c_1+c_2+4b_1^2b_2^2
	+2 a_1^2(b_1^2-2b_2^2)
	+2 a_2^2(b_2^2-2b_1^2),\\
		s_{3}&=-2(b_2^2c_1+b_1^2c_2)
	+2 a_1^2(c_2-2b_1^2b_2^2)
	+2 a_2^2(c_1-2b_1^2b_2^2),\\
	s_{4}&=c_1c_2
	+2 a_1^2c_2b_1^2
	+2 a_2^2c_1b_2^2.
\end{align*}
Meanwhile, we have
\begin{equation}
	\label{chi}
	\chi^{(i,i+1)}+\alpha/2=\pm\frac{\sqrt{\alpha^2+4 K^{(j)}}}{2},
\end{equation}
where $K^{(j)}$ are the four roots of the eq. \eqref{KKK}, $j=1,2,3,4$, $i=2 j-1$.

For the AB existence diagrams considered below, we set \(\gamma=0\), so that \(\alpha=\omega\in\mathbb{R}\). The admissibility of the eigenvalue branches is determined by the roots of Eq.  \eqref{KKK} and the associated radicands \(\omega^{2}+4K^{(i)}\). Specifically, a real root \(K^{(i)}\) generates an admissible eigenvalue-branch pair only when
\begin{equation}
	\omega^{2}+4K^{(i)}<0.
\end{equation}
For a complex-conjugate pair \(K^{(m)}=(K^{(n)})^{*}\), the corresponding radicands are also complex conjugates, and complex conjugation relates the eigenvalue branches associated with the two roots. The boundaries separating different admissible-branch regimes are therefore determined by the multiple-root conditions of Eq.  \eqref{KKK}, together with the critical condition
\begin{equation}
	\omega^{2}+4K^{(i)}=0
\end{equation}
for a real root \(K^{(i)}\).

The admissibility condition determines the number of admissible eigenvalue-branch pairs, but different pairs need not correspond to distinct intensity structures. To distinguish structurally inequivalent wave profiles, we introduce structural-equivalence classes. For the three carrier-wavenumber configurations considered here, the spectral curve satisfies
\begin{equation}
	\lambda(-\chi)=-\lambda(\chi).
\end{equation}
Branches related by this symmetry have opposite spectral parameters and share the same nonzero value of \(|\operatorname{Im}\lambda|\). The corresponding DT solutions have component intensity profiles related by
\begin{equation}
	(x,t)\mapsto(-x,-t),
\end{equation}
which represents a half-turn in the \((x,t)\) plane. We therefore group such branches into the same structural-equivalence class, conveniently labeled by their common nonzero value of \(|\operatorname{Im}\lambda|\). Thus, distinct admissible eigenvalue-branch pairs may represent the same intensity structure up to this spatiotemporal transformation.

\begin{figure}[htbp]
\includegraphics[width=0.9\linewidth]{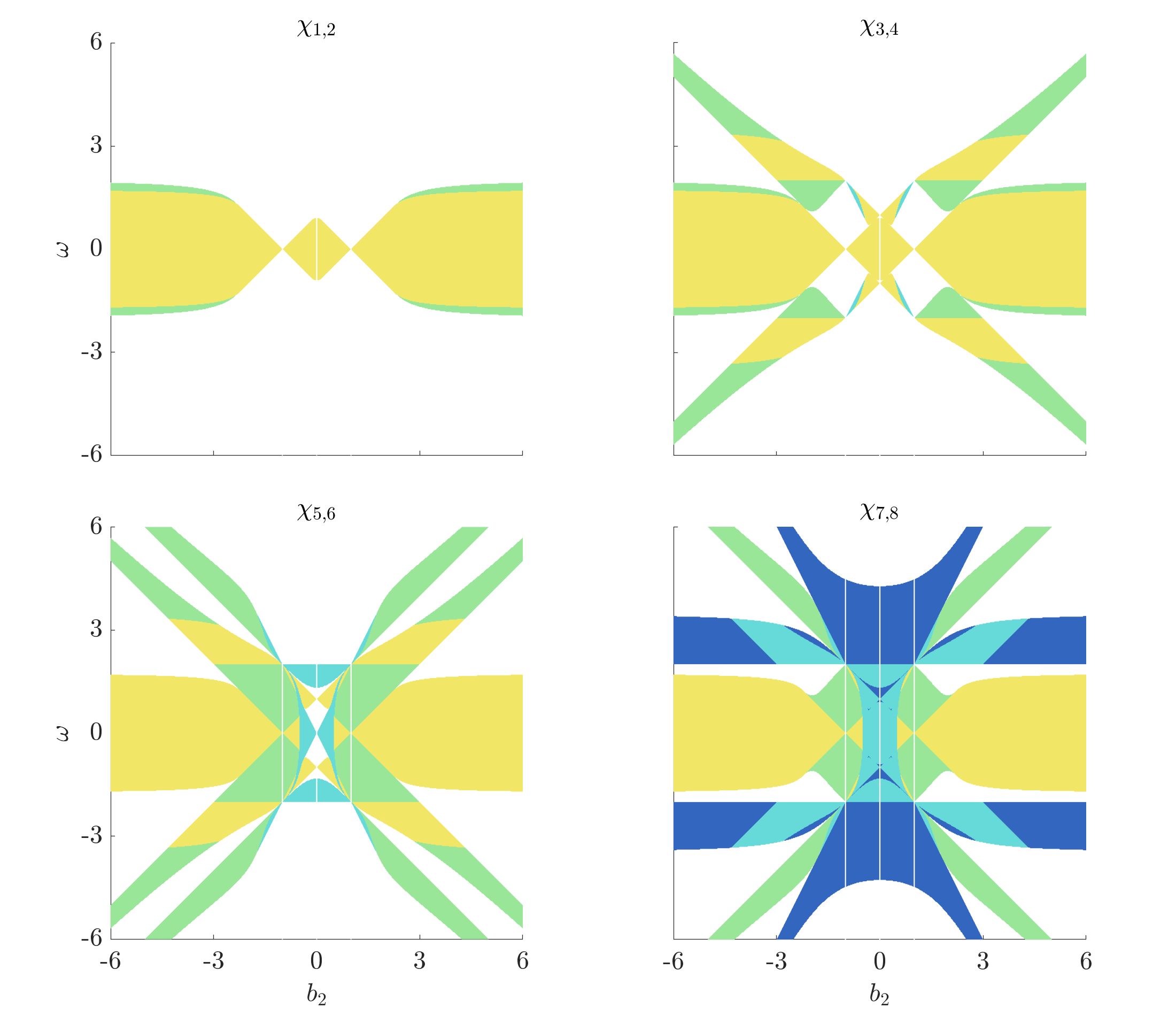}
\caption{Structural-equivalence diagram in the \((b_2,\omega)\) plane for \(a_1=a_2=1\) and \(b_1=1\). The four colored regions correspond to structurally equivalent ST states (dark blue), structurally equivalent ABs (light green), structurally inequivalent ST states (cyan), and structurally inequivalent ABs (yellow). The three white vertical lines mark the special carrier-wavenumber configurations \(b_2=0\) and \(b_2=\pm b_1\).}
\label{fig:puquxian} 
\end{figure}

The existence diagram, branch-resolved MI gain and structural-equivalence classification define the admissible branches. We set \(a_1=a_2=1\) and \(b_1=1\), with \(b_2\neq0,\pm1\). Figure  \ref{fig:puquxian} summarizes the resulting branch structure in the \((b_2,\omega)\) plane.

Figure \ref{fig:puquxian} summarizes the classification of the admissible branches in the \((b_2,\omega)\) plane. The three white vertical lines mark \(b_2=0\) and \(b_2=\pm b_1\), which are excluded from the configuration considered here, namely \(b_1b_2\neq0\) and \(|b_1|\neq|b_2|\). The colored regions distinguish the AB or ST character of the branches and the structural equivalence of their intensity profiles. In the dark-blue and light-green regions, the admissible ST states and ABs, respectively, belong to a single structural-equivalence class. In the cyan and yellow regions, the corresponding states belong to multiple structural-equivalence classes and therefore exhibit inequivalent intensity structures. We focus primarily on the yellow regions, where structurally inequivalent ABs coexist.

\begin{figure}[htbp]
	\includegraphics[width=0.9\linewidth]{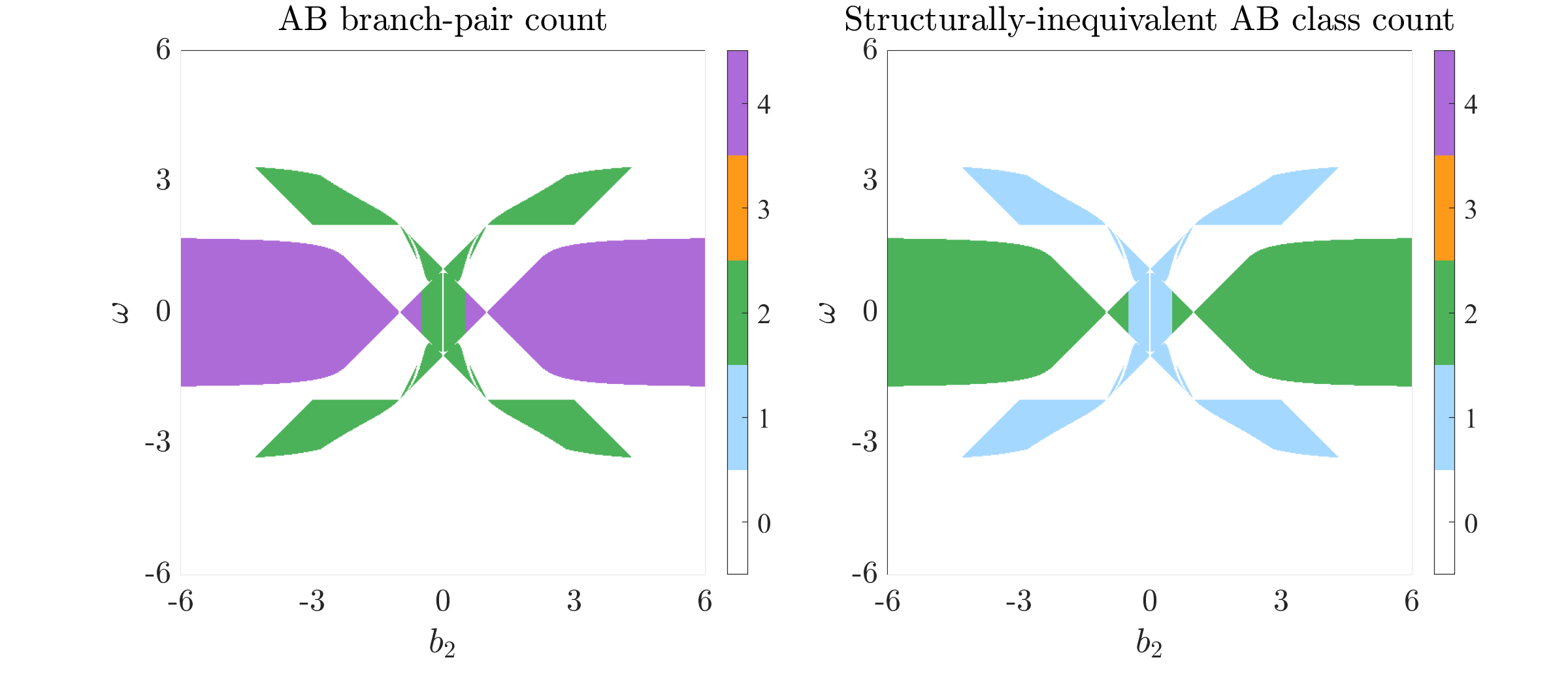} 
	\caption{Numbers of admissible AB branch pairs and structural-equivalence classes in the $(b_2,\omega)$ plane. Left: total number of admissible AB branch pairs. Right: number of structurally inequivalent AB classes.}
		\label{fig:chicount}
\end{figure}

Figure \ref{fig:chicount} reports the total number of admissible $\chi$ values in the regions of Fig.\ref{fig:puquxian}.

The characteristic-root analysis and the associated admissibility conditions determine the number of admissible AB branch pairs in each region of Fig.\ref{fig:puquxian}. The results are summarized in the left panel of Fig.\ref{fig:chicount}, which counts all admissible AB branch pairs before grouping structurally equivalent pairs. As established above, symmetry-related branches generate component intensity profiles connected by $(x,t)\mapsto(-x,-t)$ and therefore belong to the same structural-equivalence class, labeled by their common nonzero value of $|\operatorname{Im}\lambda|$.

The right panel of Fig.\ref{fig:chicount} shows that the admissible AB branch pairs form either one or two structural-equivalence classes. Comparing the two panels demonstrates that distinct admissible AB branch pairs need not correspond to distinct intensity structures. In particular, regions containing four admissible AB branch pairs have two structural-equivalence classes, with the pairs within each class generating equivalent intensity profiles under the above spatiotemporal transformation.

\section{Numerical Excitation of ABs}
In this section, we excite ABs by perturbing the background solution as
\begin{equation*}
	\label{jifaAB}
	q=q_{0}\left(1+\epsilon \cos(\omega x) \exp[\mathrm{i} \phi]\right),
\end{equation*}
where $\epsilon$ is the perturbation amplitude, $\phi$ is its phase and $i=1,2$.

For the component-wise modulation used below, we take
\begin{align}
	\label{AB}
	q_1&=q_{01}\left(1+\epsilon \cos(\omega x) \exp[\mathrm{i} \phi]\right),\\\nonumber
	q_2&=q_{02}.
\end{align}

\subsection{Spatiotemporal Shifts}

To compare the numerically generated ABs with the reference analytical solutions, we determine their spatial and temporal shifts by matching the coefficients of the same growing mode in the prescribed initial perturbation and the small deviation of the analytical AB from its asymptotic plane-wave background as $t\to-\infty$. For a fixed mode, these shifts change only its complex coefficient, leaving its wavenumber and temporal exponent unchanged. This provides a leading-order asymptotic prediction of the AB position. We consider the first occurrence of the target breather associated with each relevant spectral branch.

We write $q_j=q_{0j}(1+u_j)$, where $q_{0j}$ is the plane-wave background and $u_j$ is the relative complex perturbation. The background phases are aligned so that the prescribed perturbation and the analytical AB as $t\to-\infty$ are expressed relative to the same background. Define $\mathbf w=(\Re u_1,\Im u_1,\Re u_2,\Im u_2)^{\mathsf T}$, and let $\widehat{\mathbf w}(k,t)$ denote its spatial Fourier coefficient at the perturbation wavenumber $k=\omega>0$. The linearized evolution is governed by $\partial_t\widehat{\mathbf w}=\mathbf M(k)\widehat{\mathbf w}$, where $\mathbf M(k)$ is the background linearization matrix. Let $\mathbf v_\ell$ be the eigenvector of the target growing mode, with $\ell$ denoting its mode index, such that $\mathbf M(k)\mathbf v_\ell=s\mathbf v_\ell$. The linearization matrix and the modal decomposition are given in Appendix  B.

Here, $s=\Gamma+\mathrm{i}\nu$, where $\Gamma>0$ is the growth rate and $\nu$ is the temporal phase rate. Let $c_0$ denote the target modal coefficient of the prescribed perturbation at $t=0$. For the unshifted analytical AB, let $C$ denote the coefficient multiplying $e^{st}$ in the same mode as $t\to-\infty$. Using the same background-phase convention and eigenvector normalization, the corresponding growing components satisfy
	\begin{align*}
		\widehat{\mathbf w}_{\ell}^{\mathrm{lin}}(k,t)
		&=c_0\mathbf v_\ell e^{st},\\
		\widehat{\mathbf w}_{\ell}^{\mathrm{AB}}(k,t)
		&\sim C\mathbf v_\ell e^{st},
		\qquad t\to-\infty.
	\end{align*}
Here, $\widehat{\mathbf w}_{\ell}^{\mathrm{lin}}$ and $\widehat{\mathbf w}_{\ell}^{\mathrm{AB}}$ denote the contributions of the selected $\ell$th mode to the linearized perturbation and the analytical AB perturbation, respectively.
The asymptotic limit applies to the second relation. The parameters $x_0$ and $t_0$ enter the DT solution through $x-x_0$ and $t-t_0$, respectively, and the unshifted reference is defined by $x_0=t_0=0$. The calculation of $c_0$ and $C$ is detailed in Appendix  C.

Introducing the internal coordinates $x-x_0$ and $t-t_0$ multiplies the analytical growing-mode coefficient by $e^{-\mathrm{i}kx_0-st_0}$. Matching this coefficient to that of the prescribed initial perturbation gives
\begin{equation}
	\label{c0}
	c_0=C e^{-\mathrm{i}kx_0-(\Gamma+\mathrm{i}\nu)t_0}.
\end{equation}
Taking the modulus and phase of Eq.  \eqref{c0}, we obtain
\begin{align*}
	|c_0|&=|C|e^{-\Gamma t_0},\\
	kx_0+\nu t_0
	&=\arg(C/c_0)+2\pi m,
	\qquad m\in\mathbb Z.
\end{align*}
For $c_0C\neq0$, the resulting shifts are
\begin{equation}
	\label{x0t0}
	t_0=\frac{\ln|C/c_0|}{\Gamma},
	\qquad
	x_0=
	\frac{\arg(C/c_0)-\nu t_0+2\pi m}{k}.
\end{equation}

Thus, the temporal shift is determined by the modal amplitude ratio, while the spatial shift depends on both the phase difference and the phase change induced by the temporal shift. The integer $m$ represents equivalent positions of the periodic amplitude profile, separated by $P=2\pi/k$. For an initial perturbation of fixed shape and phase, scaled by a positive amplitude $\epsilon$, we have $c_0\propto\epsilon$. With the background and spectral parameters fixed, the predicted temporal shift therefore satisfies $t_0=\mathrm{const}-(\ln\epsilon)/\Gamma$, reflecting the longer growth time required by a weaker initial perturbation.

\begin{figure}[htbp]
	\centering
	\includegraphics[width=0.9\linewidth]{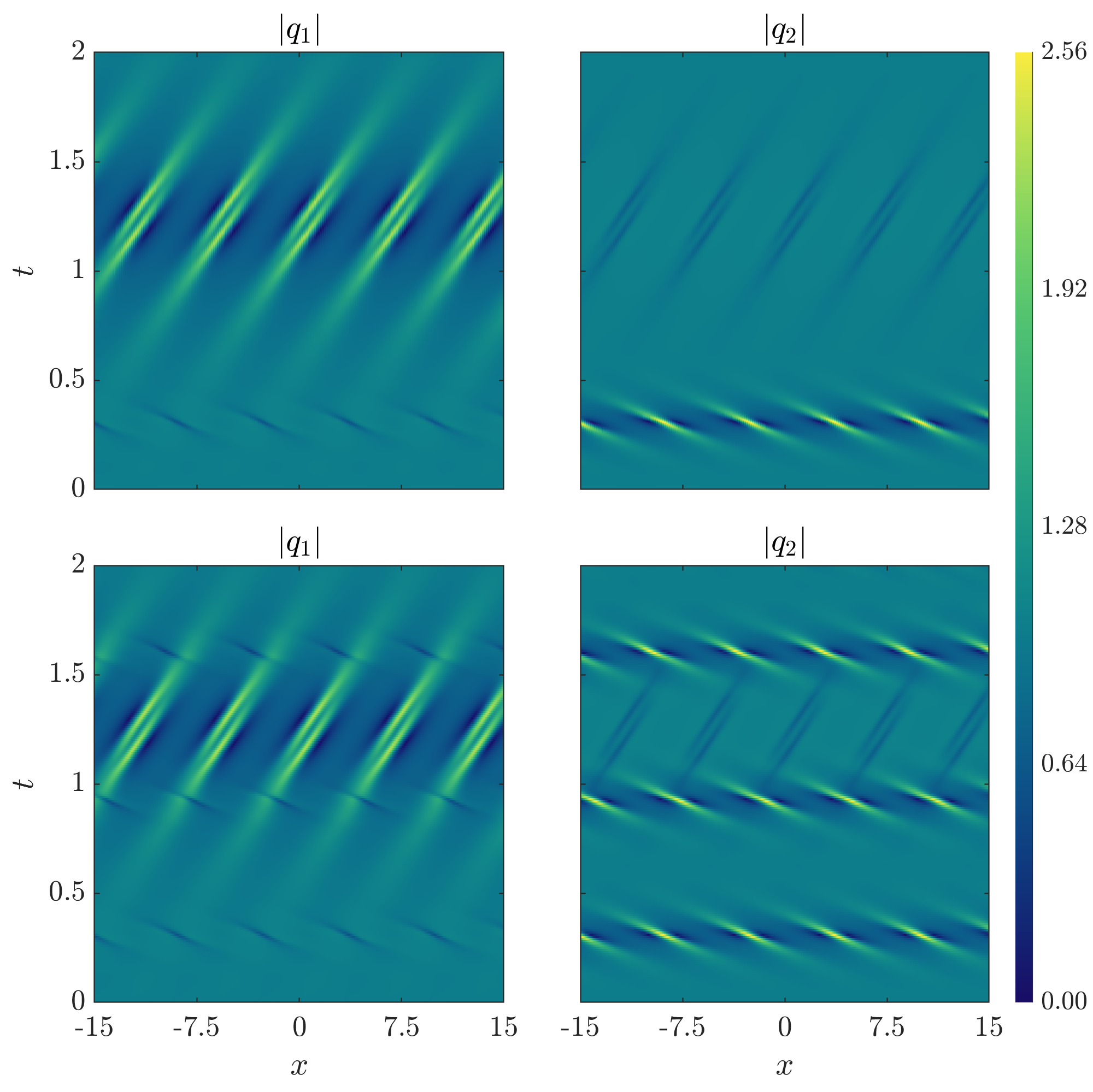}
\caption{Density plots for ABs (case 3). The upper row shows the DT reference and the lower row the numerical solution. The parameters are $b_2=4$, $\omega=1$, $\gamma=0$, $\epsilon=0.01$, $\phi=0$, $x_{0}\approx\{4.18040,-11.43454\}$, $t_{0}\approx\{1.17602,0.30783\}$, and $\lambda(\chi^{(5)},\chi^{(1)})\approx\{0.31135 + 0.97658\,\mathrm{i},1.66924 + 0.91346\,\mathrm{i}\}$.}
	\label{fig:ab3a}
\end{figure}

For ABs (case 3), as shown in Fig.\ref{fig:ab3a}, we compare the first occurrence of each of the two target branches. Within the present branch approximation, the influence of the earlier event on the growing mode associated with the later event is represented by an effective modal coefficient,
\begin{equation*}
	\widetilde c_0=\mathcal Hc_0,
	\qquad
	\mathcal H=\mathcal T\mathcal P,
\end{equation*}
where $c_0$ denotes the initial modal coefficient of the later branch. The factor $\mathcal T$ accounts for the change in the relative coefficients of its two active spectral exponentials, calculated from the asymptotic DT matrices before and after the earlier event. The factor $\mathcal P$ accounts for the background phase change and the subsequent projection onto the target mode
of the later branch.

The corrected shifts of the later branch follow from Eq. \eqref{x0t0} by replacing $c_0$ with $\widetilde c_0$ and using the corresponding modal quantities. The earlier branch uses the original matching relation. The definitions and calculations of the correction factors are given in Appendix  C.

The reference amplitude for ABs (case 3) is constructed by combining the amplitudes of two individual DT solutions. The corresponding comparison therefore assesses this branch approximation rather than a complete higher-order exact solution.

These shifts match the leading growing components and do not imply equality of the full nonlinear fields. The amplitude agreement for the first occurrence of each target branch is assessed through amplitude profiles and quantitative RMSE values in the following subsection.

\subsection{Numerical Simulations and Error Analysis}

Guided by Fig.\ref{fig:chicount}, we investigate the following AB and SRB configurations. The reference and numerical results are compared using density maps and amplitude profiles. To quantify the amplitude discrepancy, we evaluate the RMSE,
\begin{equation}
	\label{eq:rmse}
	\mathrm{RMSE}_j=
	\sqrt{
		\frac{1}{N_{\mathcal D}}
		\sum_{(x,t)\in\mathcal D}
		\left(
		|q_j^{\mathrm{ref}}(x,t)|
		-
		|q_j^{\mathrm{num}}(x,t)|
		\right)^2},
\end{equation}
where $j=1,2$, $|q_j^{\mathrm{ref}}|$ denotes the reference amplitude evaluated using the position parameters determined by the matching or registration procedures described
in this paper, and $|q_j^{\mathrm{num}}|$ denotes the numerical amplitude. Both are evaluated at the same physical coordinates on a common grid. The set $\mathcal D$ contains the discrete comparison points, and $N_{\mathcal D}$ is their total number. For the ABs, the RMSE is evaluated over the specified space--time windows. For the SRBs, it is evaluated over the stated spatial interval at each specified comparison time, with the calibrated position parameters held fixed.

\begin{figure}[htbp]
	\centering
	\includegraphics[width=0.9\linewidth]{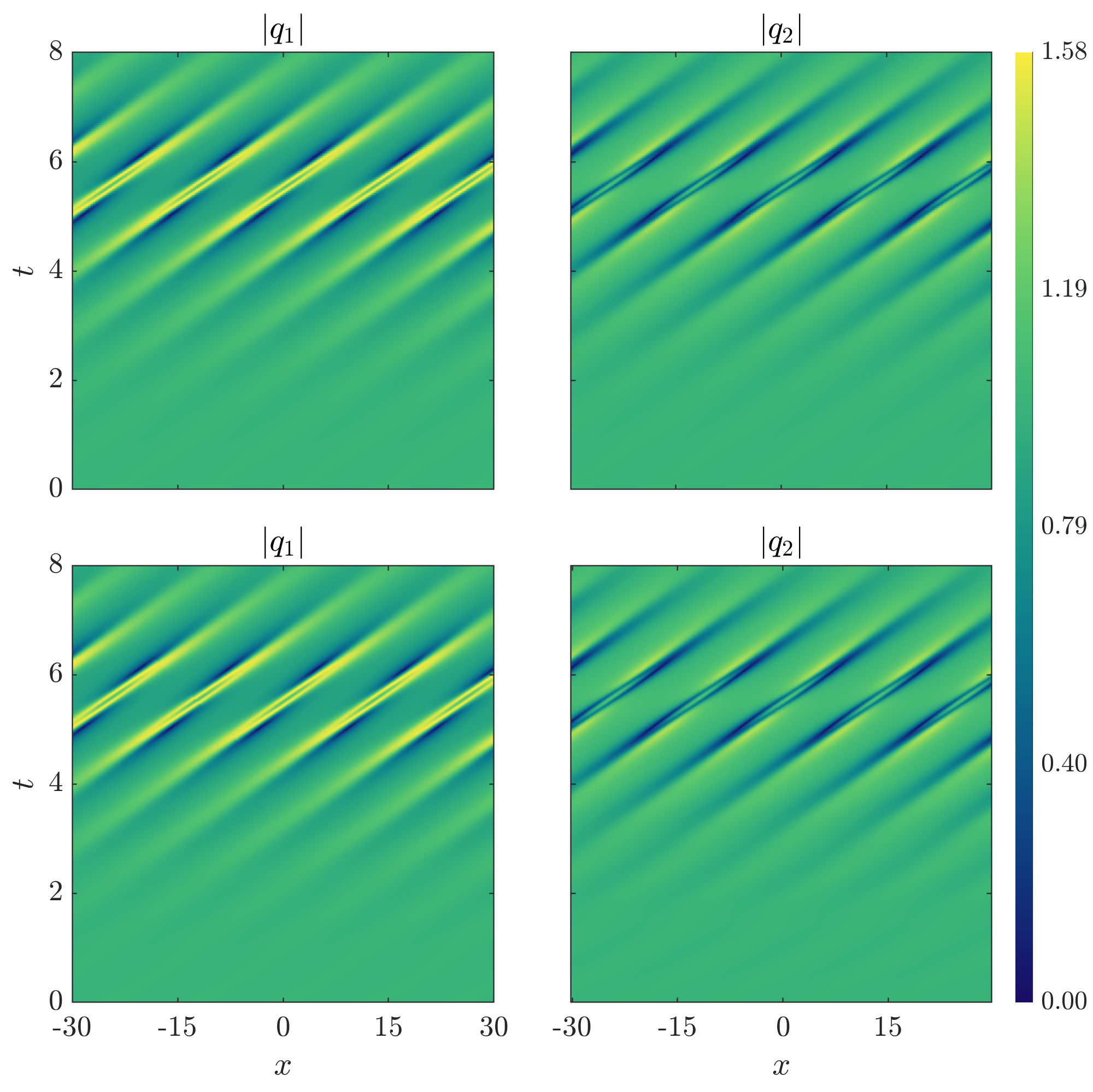}
\caption{Density plots for AB (case 1). The upper row shows the DT reference and the lower row the numerical solution. The parameters are $b_2=0.2$, $\omega=0.5$, $\gamma=0$, $\epsilon=0.01$, $\phi=0$, $x_{0}\approx6.68464$, $t_{0}\approx5.67137$, and $\lambda(\chi^{(3)})\approx-0.60317 -1.88726\, \mathrm{i}$.}
	\label{fig:ab1a}
\end{figure}

The AB example shown in Fig.\ref{fig:ab1a} corresponds to a parameter point in the blue region of the right panel of Fig.\ref{fig:chicount}, where only one structural-equivalence class of AB exists. Although two admissible AB branch pairs coexist at this point, as indicated in the left panel, they are related by the symmetry discussed above and yield equivalent intensity profiles under $(x,t)\mapsto(-x,-t)$. We therefore present one representative AB structure.

\begin{figure}[htbp]
	\centering
	\includegraphics[width=0.9\linewidth]{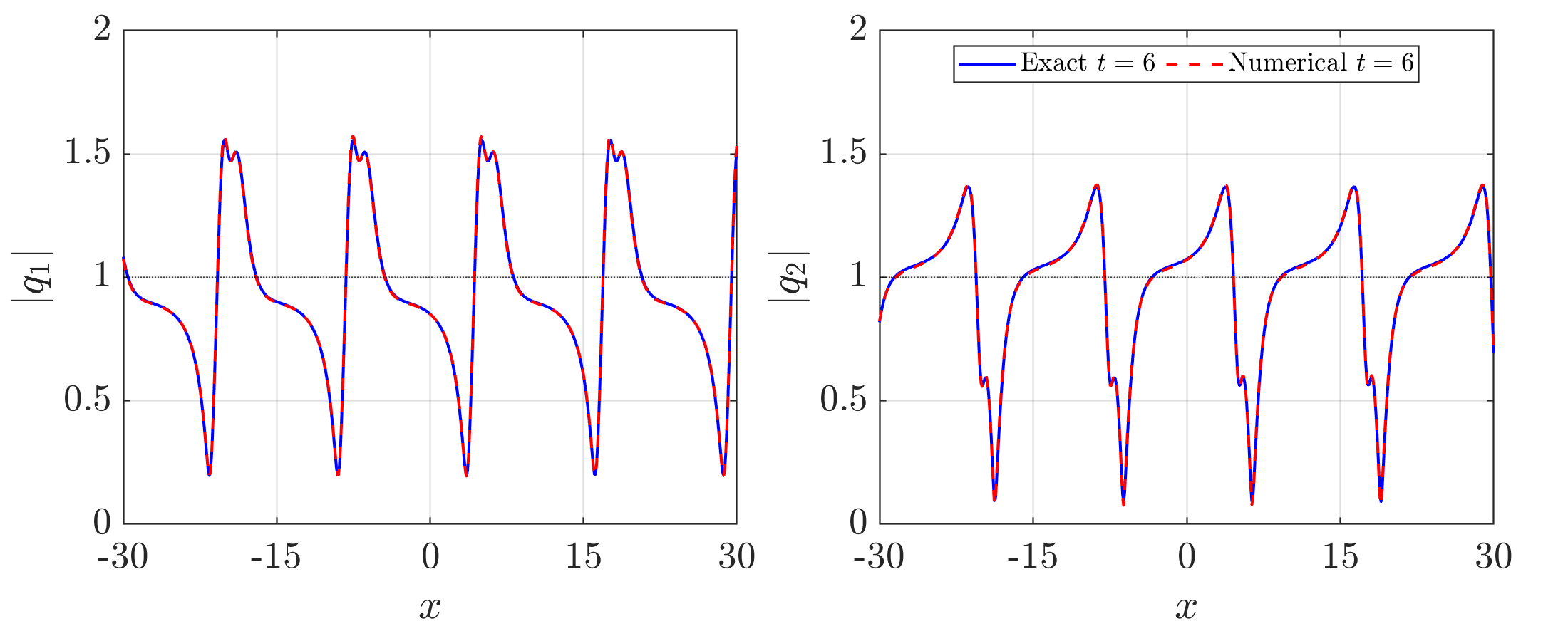}
	\caption{Amplitude plots for AB (case 1).}
	\label{fig:ab1b}
\end{figure}

Figure  \ref{fig:ab1b} compares the reference and numerical amplitude profiles at $t=6$. Over the space--time domain $|x|\leq30$ and $t\in[0,8]$, the amplitude RMSEs are $0.00435$ and $0.00633$ for the first and second components, respectively, indicating close amplitude agreement over this domain.

\begin{figure}[htbp]
	\centering
	\includegraphics[width=0.9\linewidth]{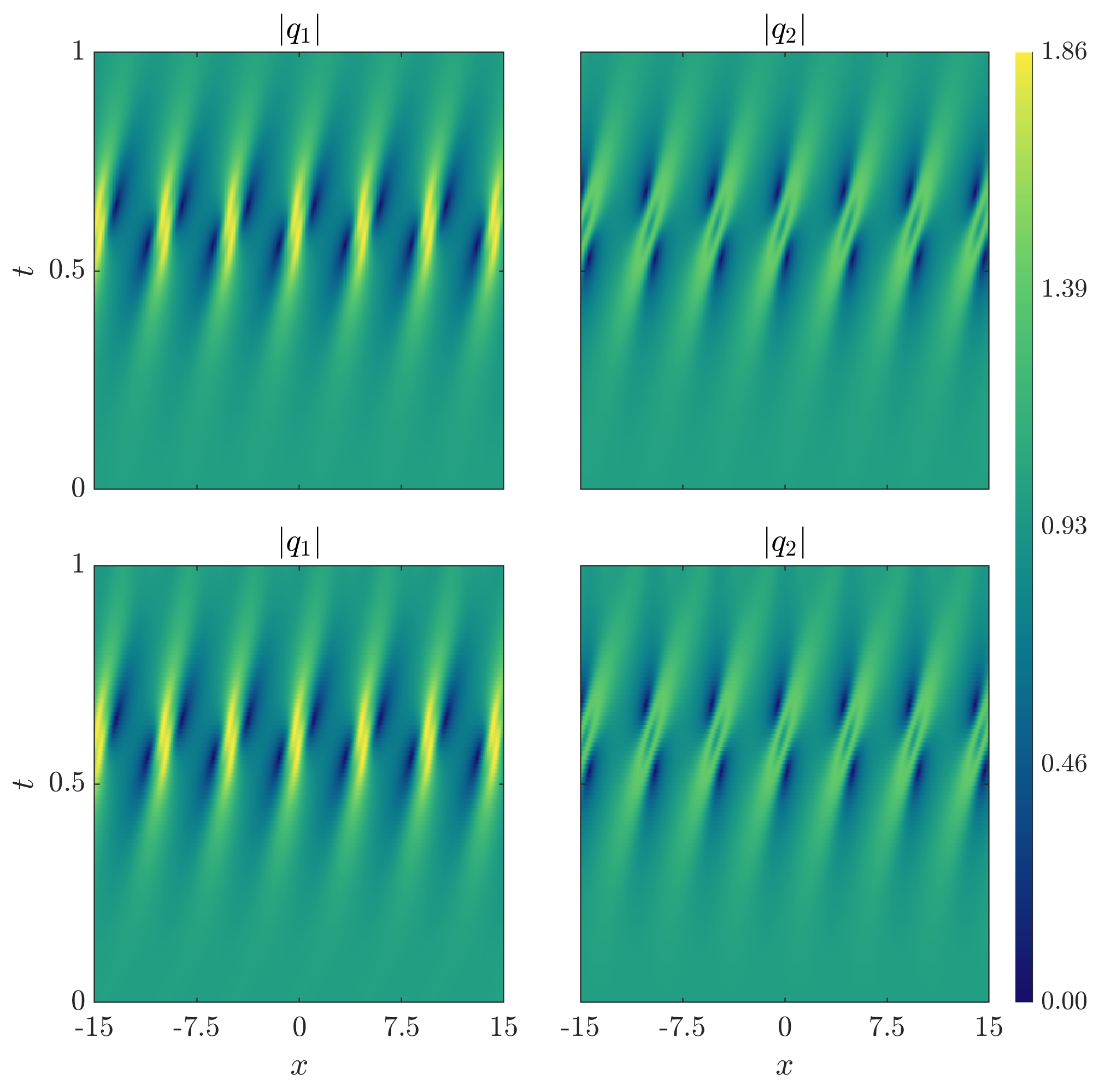}
\caption{Density plots for AB (case 2). The upper row shows the DT reference and the lower row the numerical solution. The parameters are $b_2=2.1$, $\omega=1.3$, $\gamma=0$, $\epsilon=0.01$, $\phi=0$, $x_{0}\approx-3.21202$, $t_{0}\approx0.61915$, and $\lambda(\chi^{(5)})\approx0.46415 -1.31038\,\mathrm{i}$.}
	\label{fig:ab2a}
\end{figure}

The AB (case 2), as shown in Fig.\ref{fig:ab2a}, also corresponds to a point in the blue region of the right panel of Fig.\ref{fig:chicount}. The admissible AB branches likewise belong to a single structural-equivalence class, and one representative structure is presented.

\begin{figure}[htbp]
	\centering
	\includegraphics[width=0.9\linewidth]{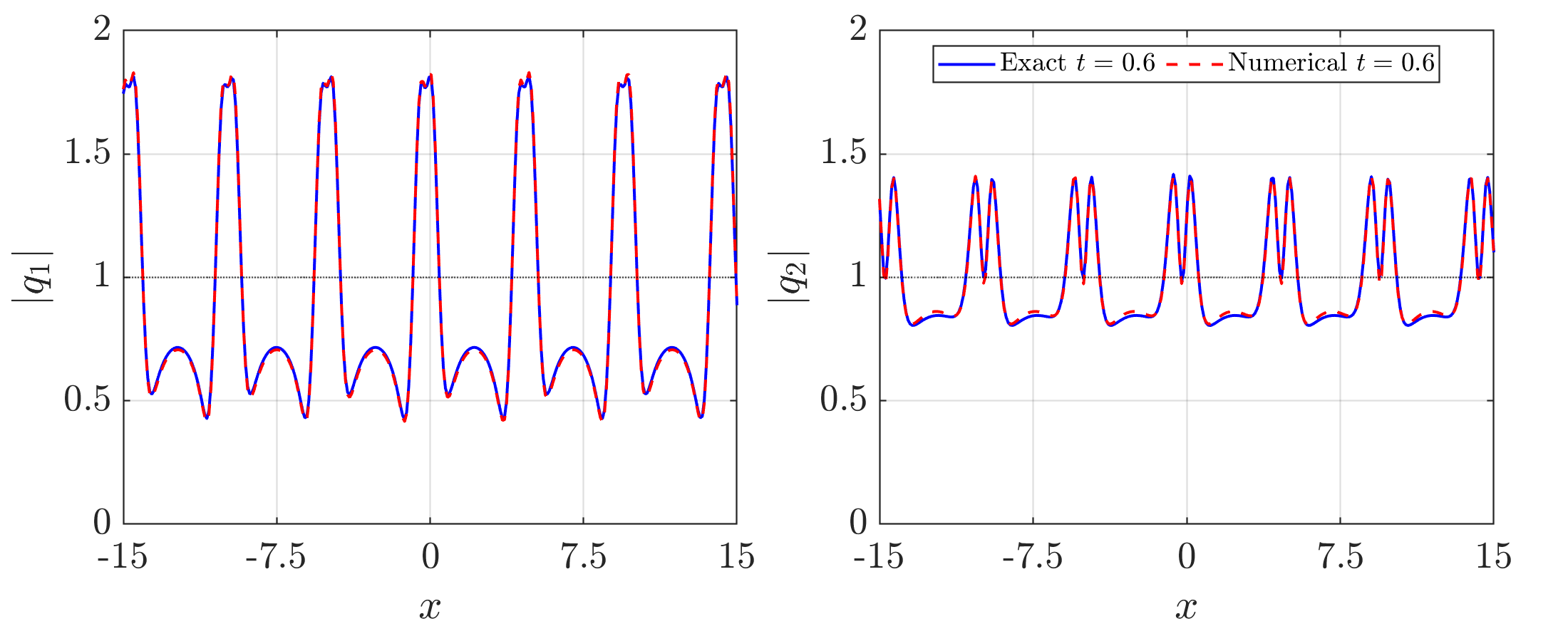}
	\caption{Amplitude plots for AB (case 2).}
	\label{fig:ab2b}
\end{figure}

Figure  \ref{fig:ab2b} compares the reference and numerical amplitude profiles at $t=0.6$. Over the space--time domain $|x|\leq15$ and $t\in[0,1]$, the amplitude RMSEs are $0.00896$ and $0.01206$ for the first and second components, respectively, indicating close amplitude agreement over this domain.

The ABs (case 3) correspond to a parameter point in the purple region of the left panel of Fig.  \ref{fig:chicount}, with four admissible $\chi$ values. The corresponding green region in the right panel contains two structural-equivalence classes of ABs. Consistent with this classification, the analytical solutions exhibit two inequivalent amplitude patterns. 

\begin{figure}[htbp]
	\centering
	\includegraphics[width=0.9\linewidth]{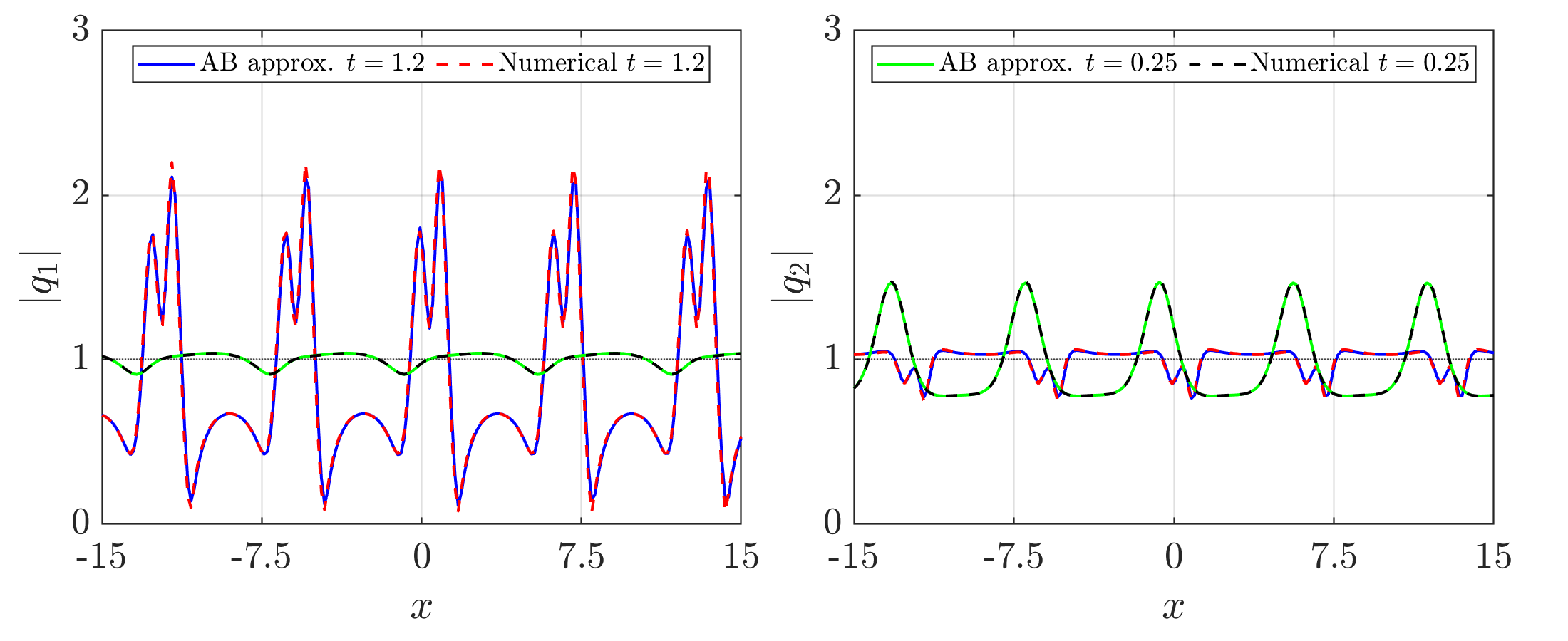}
	\caption{Amplitude plots for ABs (case 3).}
	\label{fig:ab3b}
\end{figure}

Figure  \ref{fig:ab3b} compares the reference and numerical amplitude profiles at $t=0.25$ and $t=1.2$, corresponding to the first occurrences of the earlier and later target breathers, respectively. The main peak and trough features are reproduced in both components, with some local amplitude deviations. Within $|x|\leq15$, the amplitude RMSEs for the first and second components are $0.00516$ and $0.02360$ over $t\in[0.20,0.40]$, and $0.03661$ and $0.04577$ over $t\in[1.00,1.50]$, respectively. The larger discrepancies for the later event may partly result from overlap with additional wave structures in the numerical evolution that are not captured by the two-branch amplitude reference.


\section{Mechanisms of SRB Formation}
An SRB is the nonlinear superposition of two quasi-ABs with distinct eigenvalues. Their group-velocity difference is denoted by \(\Delta V_g\). For the branch pairs considered here, the SRB condition combines nonzero MI gain \(\mathcal G\) with the relation between \(\mathcal G\) and \(\Delta V_g\) derived below. The numerical amplitude profiles are compared with the DT-based references at the same physical times, using fixed position parameters determined by multi-window amplitude least-squares registration.

When $\gamma=0$ in Eq. \eqref{chi}
\begin{align}
	\label{0chi}
	\left.\mathrm{i}\chi_i^{(i+)}+\kappa^{(i+)}=\frac{\sqrt{\alpha^2+4 K^{(j)}}}{2}\right|_{\gamma=0}.
\end{align}
For a fixed root $K^{(j)}$, the label $(i+)$ selects one member of the associated pair. The quantity $\kappa^{(i+)}$ is the leading real part after removing the $-\omega/2$ offset, as made explicit by Eq.  \eqref{shixu}.
By expanding Eq. \eqref{chi} for small \(\gamma\) and
after separating the real and imaginary parts, we obtain
\begin{align}
	\label{shixu}
	\chi^{(i)}_i&=\chi_i^{(i+)}-\gamma+\mathcal{O}(\gamma^2),\\\nonumber
	\chi^{(i)}_r&=\kappa^{(i+)}-\frac{\omega}{2}+\mathcal{O}(\gamma^2),\\\nonumber
	\chi^{(i+1)}_i&=-\chi_i^{(i+)}-\gamma+\mathcal{O}(\gamma^2),\\\nonumber
	\chi^{(i+1)}_r&=-\kappa^{(i+)}-\frac{\omega}{2}+\mathcal{O}(\gamma^2).
\end{align}
For a candidate pair $(\chi^{(i)},\chi^{(j)})$, we write $\Delta\chi_r=\chi_r^{(i)}-\chi_r^{(j)}$ and $\Delta\chi_i=\chi_i^{(i)}-\chi_i^{(j)}$.
Combining Eqs. \eqref{vg} and \eqref{shixu}, we obtain
\begin{align}
	\Delta V_g(\chi^{(i)},\chi^{(j)})&=\left| \frac{6 \Delta\chi_i \Delta\chi_r\omega+3\Delta\chi_i\omega^2}{2 \gamma}\right|,\\\nonumber
	2 \gamma \Delta V_g&=\mathcal{G},\,\, i,j=1,3,5,7,\,\,i\neq j,
\end{align} 
Equation  (17) is the branch-pair test: a candidate pair must have nonzero MI gain and satisfy the displayed gain--velocity relation. The adjacent pairs $(\chi^{(i)},\chi^{(i+1)})$ with $i=1,3,5,7$ fail this test. The remaining admissible odd-index pairs are therefore the candidates for SRB formation through nonlinear superposition.

\section{Numerical Excitation of SRBs}
In this section, we excite SRBs from a periodic background with a localized envelope,
\begin{equation*}
	q=q_{0}\left(1+\epsilon \mathcal{L}_p(x/x_w)\cos(\omega x)\exp(\mathrm{i}\phi)\right).
\end{equation*}
Here, the perturbation envelope $\mathcal L_p$ is chosen as either a hyperbolic-secant function, $\mathcal{L}_p = \sech(x/x_w)$, or a Gaussian, $\mathcal{L}_p = \exp(-x^2/x_w^2)$.

For the component-wise modulation, we use
\begin{align}
		q_1&=q_{01}\left(1+\epsilon \mathcal{L}_p(x/x_w)\cos(\omega x)\exp(\mathrm{i}\phi)\right),\\\nonumber
		q_2&=q_{02}.
\end{align}
\subsection{Spatiotemporal Shifts}
For the SRBs, we determine the position parameters through multi-window amplitude least-squares registration. Initial estimates of the spatial and temporal shifts are obtained by matching the peak and trough features of the corresponding branches. The position parameters of each DT solution are then jointly calibrated using multistart nonlinear optimization. The objective is a weighted sum of squared differences between the analytical and numerical amplitudes, evaluated for both components at identical physical times within prescribed space--time windows. Each four-fold DT solution uses a single fixed set of calibrated position parameters, with no further adjustment for individual comparison profiles.

For SRB (case 3) shown in Fig.\ref{fig:srb3a}, the position parameters of the two constituent parts are calibrated separately. Their amplitudes are then combined using the prescribed weights to construct the reference amplitude. The amplitude RMSEs are evaluated over the specified comparison regions at the same physical times, with all calibrated parameters held fixed. These errors quantify the amplitude agreement after registration.
\subsection{Numerical Simulations and Error Analysis}
\begin{figure}[htbp]
	\centering
	\includegraphics[width=0.9\linewidth]{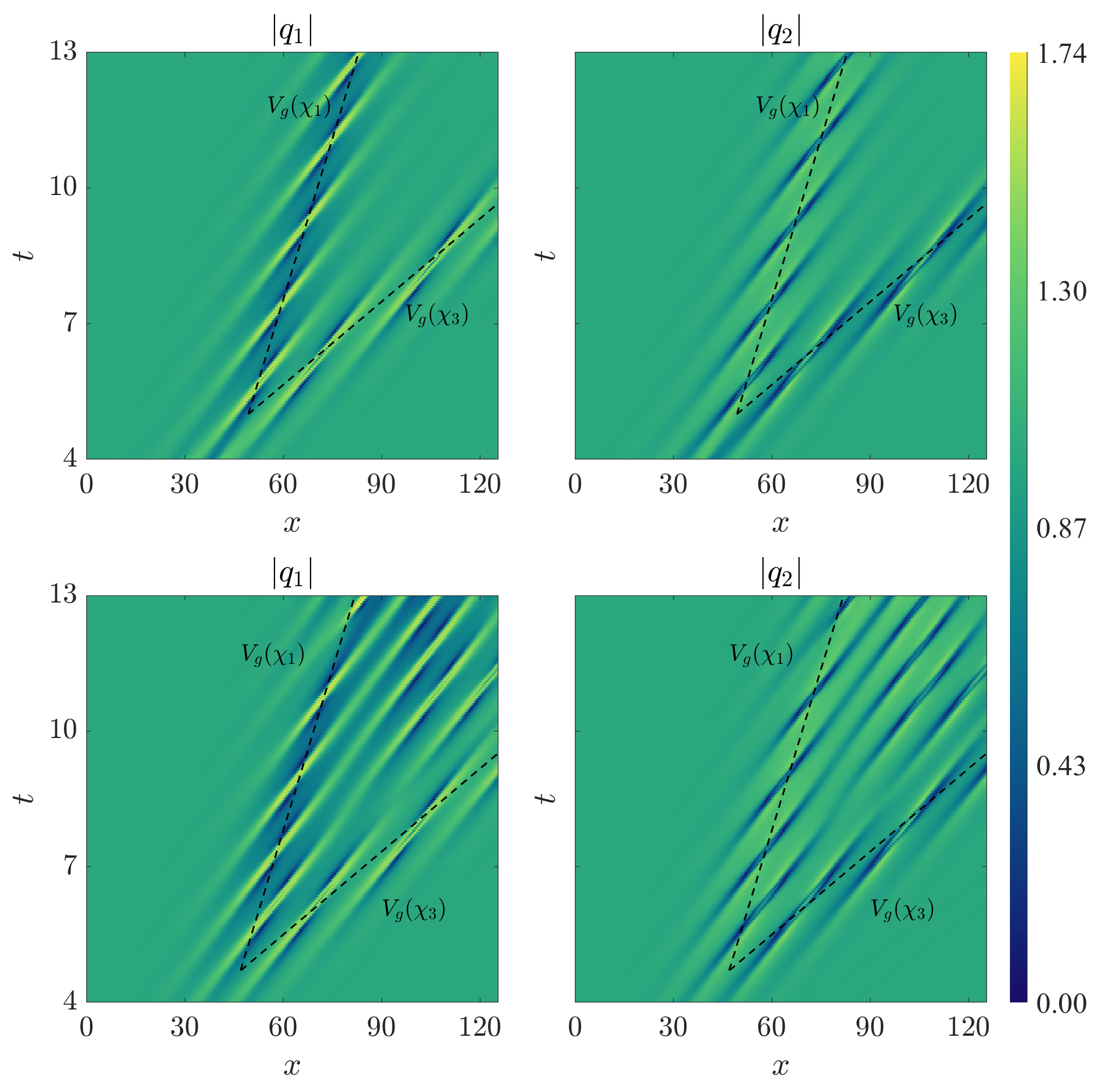}
\caption{Density plots for SRB (case 1). The upper row shows the DT reference and the lower row the numerical solution. The parameters are $b_2=0.2$, $\omega=0.5$, $\gamma=0.08$, $\epsilon=0.01$, $\phi=0$, $x_w=6$, $x_{0}\approx\{31.08697, 0.50310\}$, $t_{0}\approx\{1.62026, 1.75471\}$, and $\lambda(\chi^{(1)},\chi^{(3)})\approx\{-0.61446+1.69492\,\mathrm{i}, -0.46544-2.00553\,\mathrm{i}\}$.}
	\label{fig:srb1a}
\end{figure}

Figure \ref{fig:srb1a} compares the first-order SRB formed from the quasi-AB branches associated with $K^{(1)}$ and $K^{(2)}$ in Eq.\eqref{KKK} with the numerical evolution from a localized periodic perturbation. The shaded regions identify structures outside the exact SRB profile.

\begin{figure}[htbp]
	\centering
	\includegraphics[width=0.9\linewidth]{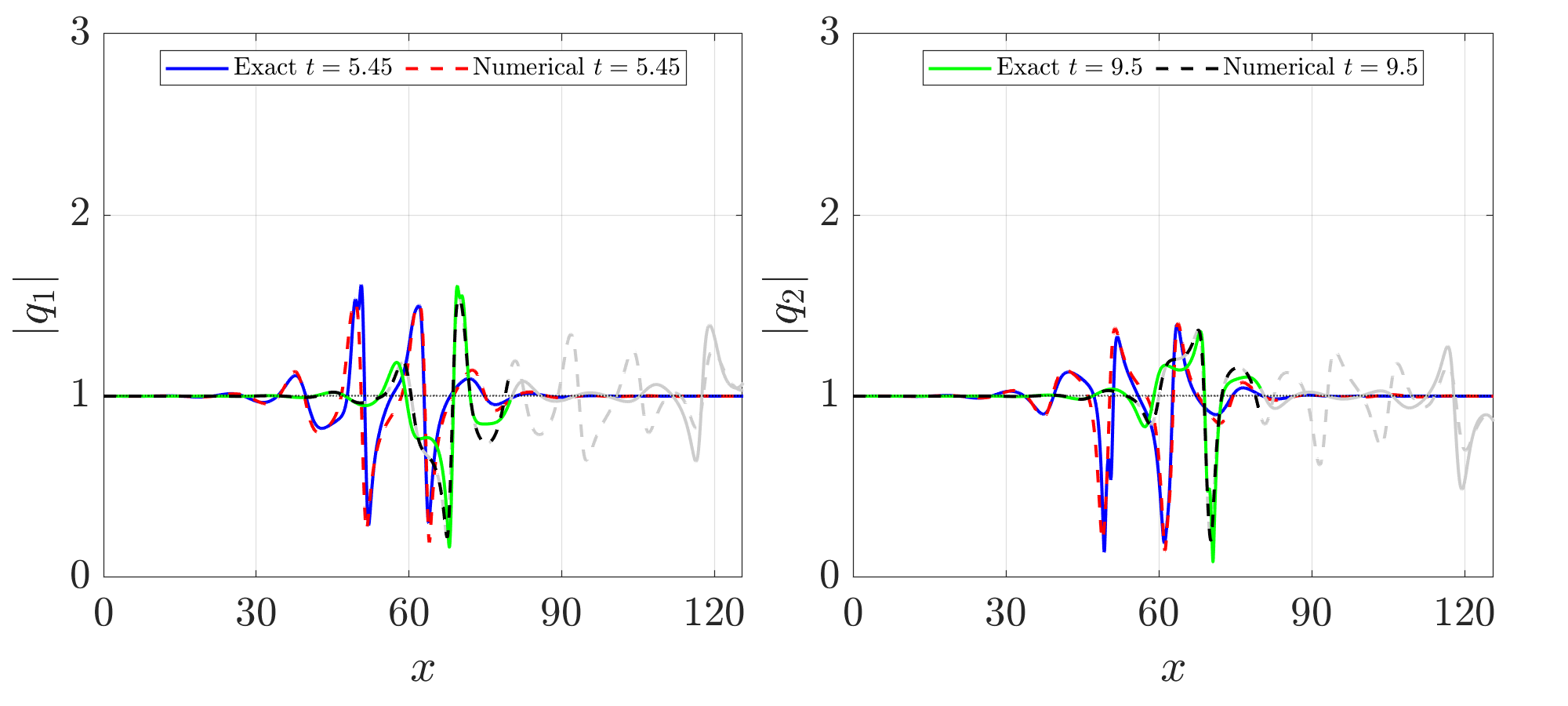}
	\caption{Amplitude plots for SRB (case 1).}
	\label{fig:srb1b}
\end{figure}

Figure \ref{fig:srb1b} compares the amplitudes of the registered SRB (case 1) solution and the numerical solution at the same physical times, $t=5.45$ and $t=9.50$, using a single fixed set of calibrated shift parameters. At $t=5.45$, the amplitude RMSEs over $x\in[0,40\pi]$ are $0.07644$ and $0.06325$ for the first and second components, respectively. At $t=9.50$, the corresponding RMSEs over the retained region $x\in[0,80]$ are $0.05914$ and $0.04535$. The comparison indicates agreement in the principal peak--trough structures, with localized discrepancies in their amplitudes. At $t=9.50$, the profiles for $x>80$ are shown in gray to distinguish the additional structures generated in the numerical evolution from the target SRB. This region is retained for completeness but excluded from the reported RMSE calculation.

\begin{figure}[htbp]
	\centering
	\includegraphics[width=0.9\linewidth]{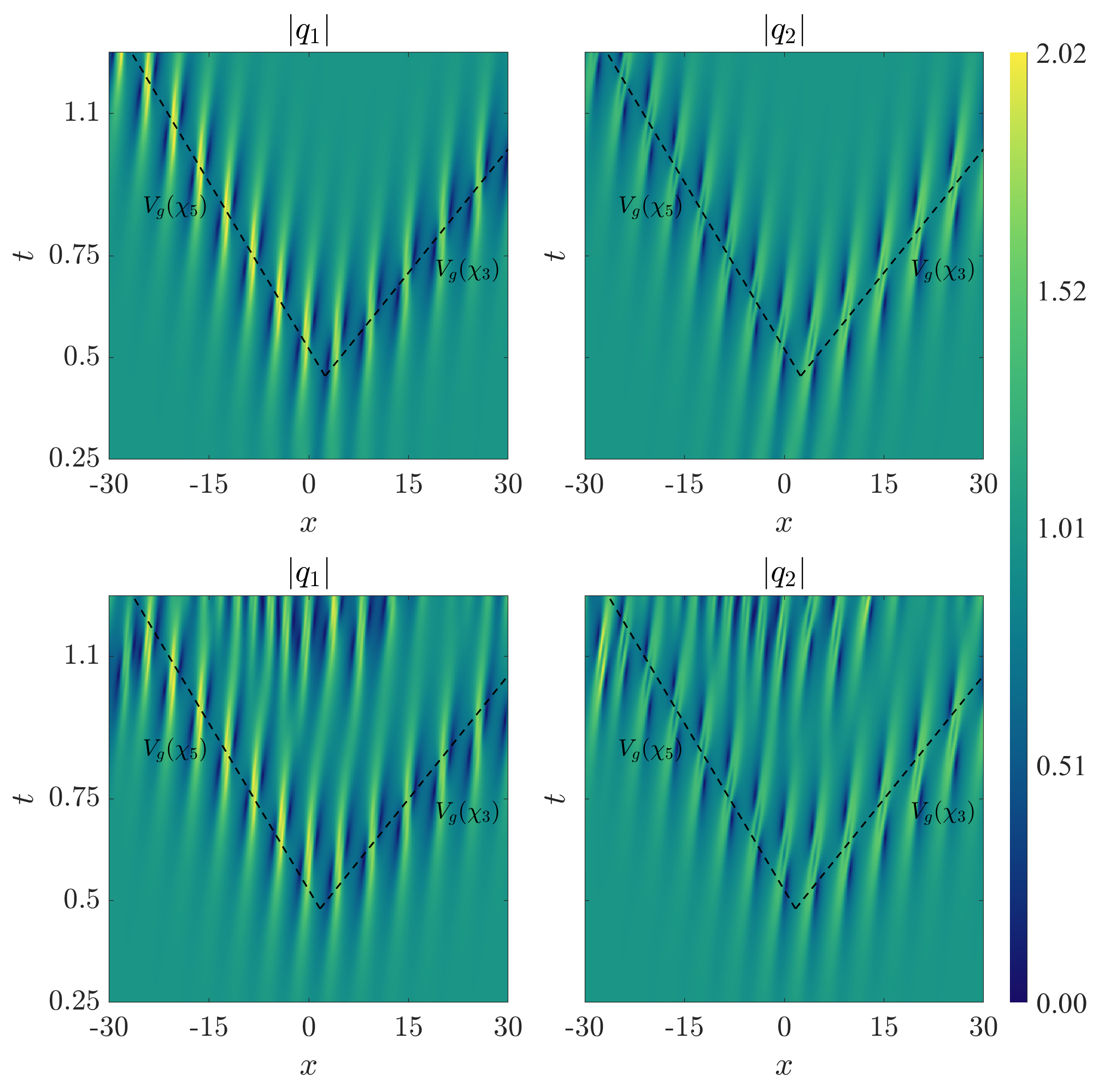}
\caption{Density plots for SRB (case 2). The upper row shows the DT reference and the lower row the numerical solution. The parameters are $b_2=2.1$, $\omega=1.3$, $\gamma=0.1$, $\epsilon=0.01$, $\phi=0$, $x_w=6$, $x_{0}\approx\{8.84420, -6.49553\}$, $t_{0}\approx\{0.07220, 0.10597\}$, and $\lambda(\chi^{(5)}, \chi^{(3)})\approx\{0.50539+1.29945\,\mathrm{i}, 0.42004-1.32773\,\mathrm{i}\}$.}
	\label{fig:srb2a}
\end{figure}

Figures  \ref{fig:srb2a} compare the SRB formed from the quasi-AB branches associated with $K^{(2)}$ and $K^{(3)}$ with the numerical evolution.

\begin{figure}[htbp]
	\centering
	\includegraphics[width=0.9\linewidth]{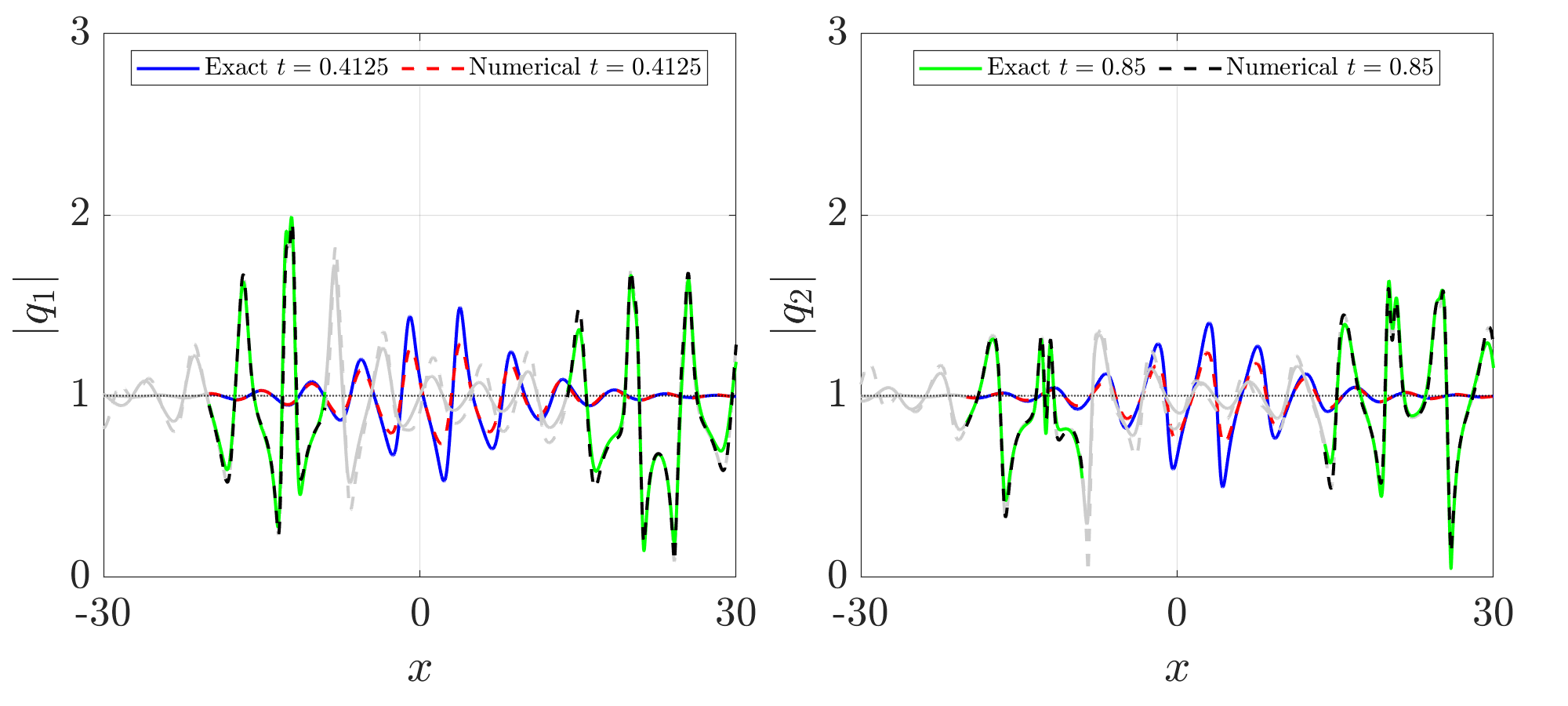}
	\caption{Amplitude plots for SRB (case 2).}
	\label{fig:srb2b}
\end{figure}

Figure \ref{fig:srb2b} presents two stages of the SRB (case 2) evolution at $t=0.4125$ and $t=0.85$. At the earlier time, the oscillatory structure is concentrated near the center of the computational domain, whereas the later profile exhibits two separated wave packets. The registered reference captures the principal peak--trough structures of the numerical solution, although differences in the peak heights and trough depths remain.

The amplitude RMSEs for the two components are $0.05169$ and $0.05152$ at $t=0.4125$, and $0.05621$ and $0.04338$ at $t=0.85$. These values are calculated over the colored regions: $x\in(-20,30]$ at the earlier time and $x\in(-20,-9)\cup(14,30]$ at the later time. The gray portions remain visible but are excluded from these statistics. Both comparisons use identical physical times for the reference and numerical solutions and the same fixed set of calibrated shift parameters.

\begin{figure}[htbp]
	\centering
	\includegraphics[width=0.9\linewidth]{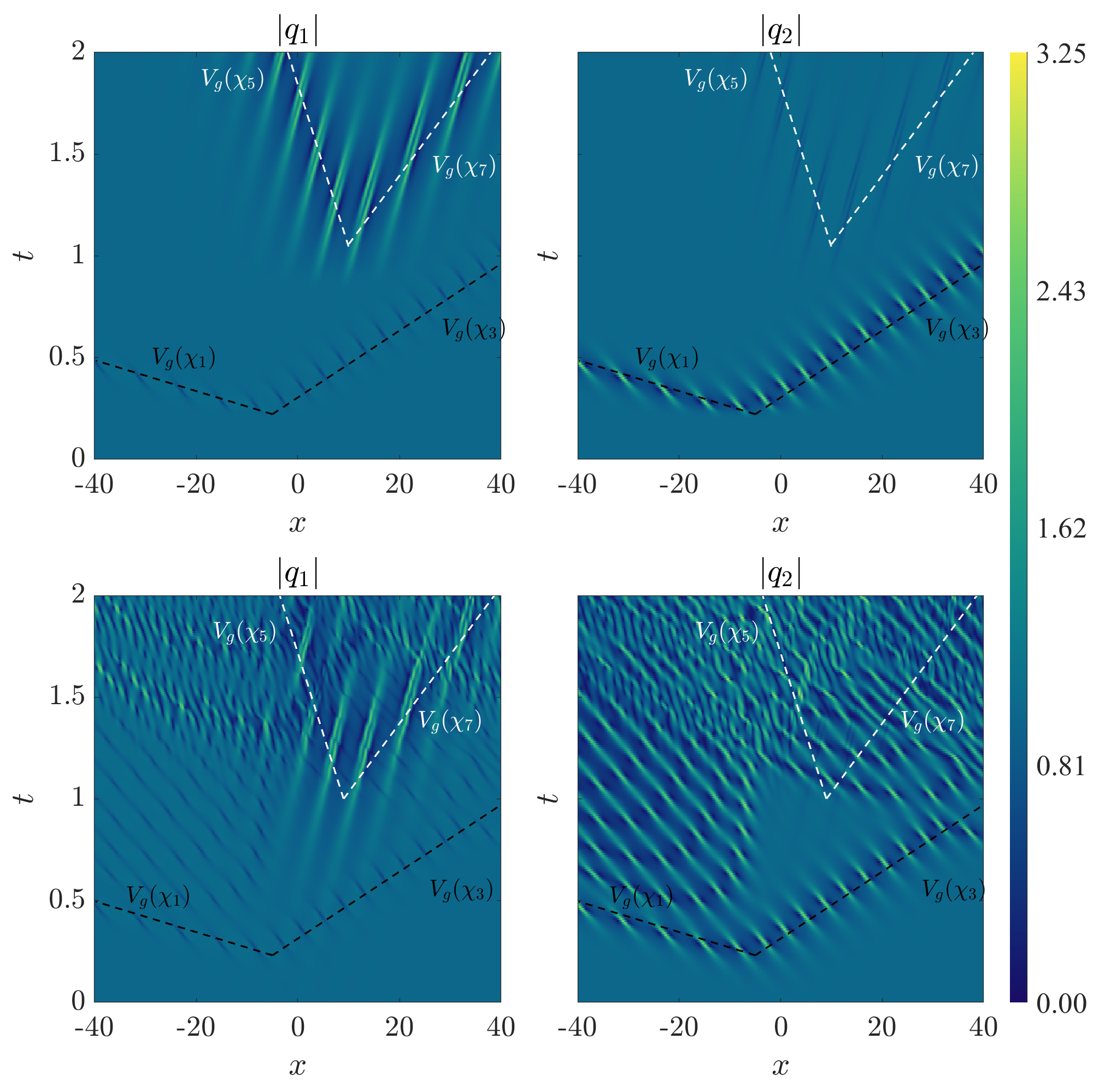}
\caption{Density plots for SRBs (case 3). The upper row shows the DT reference and the lower row the numerical solution. The parameters are $b_2=4$, $\omega=1$, $\gamma=0.1$, $\epsilon=0.01$, $\phi=0$, $x_w=5$, $x_{0}\approx\{-17.18574, 13.79590, -12.36822, 10.39323\}$, $t_{0}\approx\{0.03439, 0.23287, 0.05368, 0.04308\}$, and $\lambda(\chi^{(7)},\chi^{(5)},\chi^{(3)},\chi^{(1)})\approx\{0.22940-1.01012\,\mathrm{i}, 0.40124+0.97396\,\mathrm{i}, 1.59953-0.93288\,\mathrm{i}, 1.74140+0.91498\,\mathrm{i}\}$.}
	\label{fig:srb3a}
\end{figure}

At the parameter point in Fig.\ref{fig:srb3a}, four admissible $\chi$ branches form two SRB pairs. The exact solution is their nonlinear superposition. 

\begin{figure}[htbp]
	\centering
	\includegraphics[width=0.9\linewidth]{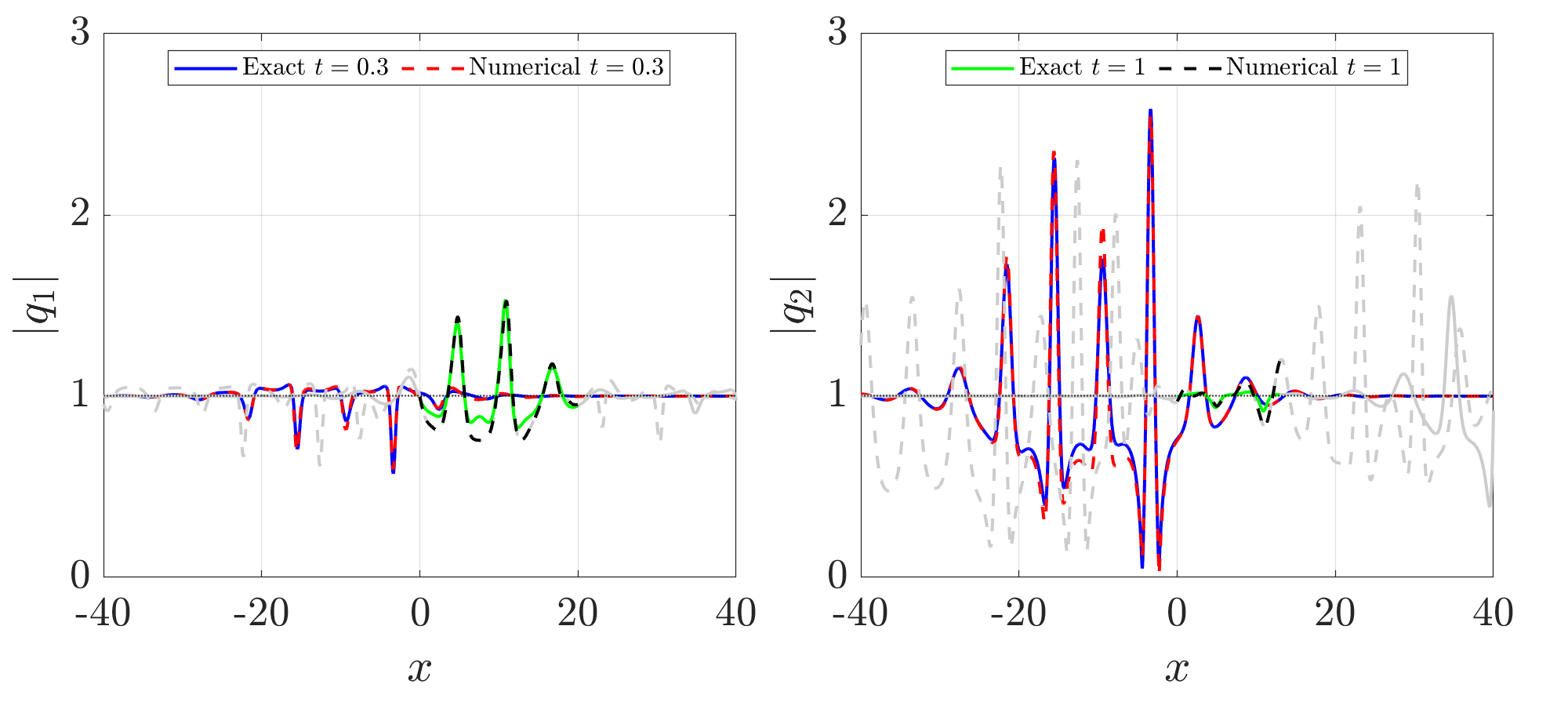}
	\caption{Amplitude plots for SRBs (case 3).}
	\label{fig:srb3b}
\end{figure}

Figure  \ref{fig:srb3b} compares the reference and numerical amplitude profiles at $t=0.30$ and $t=1.00$ for the earlier and later target events, respectively. The reference amplitudes are constructed from the prescribed weighted combination of two separately calibrated parts. All comparisons use identical physical times and fixed calibrated position parameters. The reference captures the principal peak--trough features of the numerical solution, with localized differences in peak heights and trough depths. Additional structures in the numerical evolution may contribute to these discrepancies where they overlap with the target patterns.

At $t=0.30$, the amplitude RMSEs over $x\in[-40,40]$ are $0.00907$ and $0.04187$ for the first and second components, respectively. At $t=1.00$, the corresponding values are $0.05737$ over $x\in[0,20]$ for the first component and $0.04702$ over $x\in[0,13]$ for the second component. The portions outside these later-time comparison regions are shown in gray and excluded from the reported statistics. These errors quantify the local amplitude agreement after registration with the weighted reference.

\section{Conclusion}
We have analyzed vector breathers in the two-component CSS system with \(b_1b_2\neq0\) and \(|b_1|\neq|b_2|\). The characteristic-root structure and admissibility conditions determine the AB existence regions. The structural-equivalence classification distinguishes the number of admissible branch pairs from the number of inequivalent intensity structures. Spectrally symmetric branch pairs generate intensity profiles related by \((x,t)\mapsto(-x,-t)\) and belong to the same structural-equivalence class.

For SRBs, the relation between MI gain and the group-velocity difference of the constituent quasi-ABs selects branch combinations whose nonlinear superposition yields SRBs. Numerical evolutions from localized perturbations on plane-wave backgrounds reproduce the principal features of the target AB and SRB structures. Their spatiotemporal positions are determined through asymptotic growing-mode matching for ABs and multi-window amplitude least-squares registration for SRBs. Component-wise amplitude RMSEs quantify agreement with the DT-based references over specified comparison regions. The present analysis provides a basis for investigating higher-order SRBs and related coupled higher-order systems.

The analysis and numerical simulations use dimensionless variables. The background amplitudes, wavenumbers, and perturbation parameters therefore refer to the normalized CSS system. Connecting these results quantitatively to a specific optical platform requires a dimensional scaling consistent with that platform's dispersion and nonlinear coefficients.

\appendix
\section{Darboux Transformation}
\subsection{Fundamental Darboux Transformation}
\label{A}
For the plane-wave background of the CSS equation \eqref{function}, a vector solution of the Lax pair \eqref{lax} at $\lambda=\lambda_1$ is
\begin{equation}
	\bm\Phi_1=\bm P_1\bm Q_1\bm R_1\mathbf c,
\end{equation}
where $\mathbf c=(c_1,\ldots,c_5)^{\mathsf T}$ is a nonzero constant vector.
The matrices are given by
\begin{align}
	\bm{P_1}&=\begin{bmatrix}
		1&0&0&0&0\\
		0&\text{Exp}(\mathrm{i}\theta_1)&0&0&0\\
		0&0&\text{Exp}(-\mathrm{i}\theta_1)&0&0\\
		0&0&0&\text{Exp}(\mathrm{i}\theta_2)&0\\
		0&0&0&0&\text{Exp}(-\mathrm{i}\theta_2)
	\end{bmatrix},
\end{align}
\begin{align*}
	\bm{Q_1}&=
\begin{bmatrix}
	1 & 1 & 1 & 1 & 1\\[4pt]
	\dfrac{a_1}{b_1+\chi_1} & \dfrac{a_1}{b_1+\chi_2} & \dfrac{a_1}{b_1+\chi_3} & \dfrac{a_1}{b_1+\chi_4} & \dfrac{a_1}{b_1+\chi_5}\\[8pt]
	\dfrac{-a_1}{b_1-\chi_1} & \dfrac{-a_1}{b_1-\chi_2} & \dfrac{-a_1}{b_1-\chi_3} & \dfrac{-a_1}{b_1-\chi_4} & \dfrac{-a_1}{b_1-\chi_5}\\[8pt]
	\dfrac{a_2}{b_2+\chi_1} & \dfrac{a_2}{b_2+\chi_2} & \dfrac{a_2}{b_2+\chi_3} & \dfrac{a_2}{b_2+\chi_4} & \dfrac{a_2}{b_2+\chi_5}\\[8pt]
	\dfrac{-a_2}{b_2-\chi_1} & \dfrac{-a_2}{b_2-\chi_2} & \dfrac{-a_2}{b_2-\chi_3} & \dfrac{-a_2}{b_2-\chi_4} & \dfrac{-a_2}{b_2-\chi_5}
\end{bmatrix},\\\nonumber
\bm{R_1}&=
\begin{bmatrix}
	e^{X_1} & 0 & 0 & 0 & 0\\
	0 & e^{X_2} & 0 & 0 & 0\\
	0 & 0 & e^{X_3} & 0 & 0\\
	0 & 0 & 0 & e^{X_4} & 0\\
	0 & 0 & 0 & 0 & e^{X_5}
\end{bmatrix},\nonumber
\end{align*}
where $\chi_i$, $i=1,2,3,4,5$ are the roots of the characteristic equation \eqref{tezhengfangcheng} and
\begin{align}
	\label{NX}
	N_i&=\chi_i^3-6(a_1^2+a_2^2)\chi_i+2(b_1^2+b_2^2)\lambda_1,\nonumber\\
	X_i&=\mathrm{i}\left[\chi_i(x-x_0)+N_i(t-t_0)\right].
\end{align}
The fundamental DT for focusing CSS is
\begin{equation}
	\bm{T}=\bm{I}-\frac{\lambda_1-\lambda_1^*}{\lambda-\lambda_1^*}\Pi_1,\quad \Pi_1=\frac{\bm{\Phi}_1\bm{\Phi}^{\dagger}_1}{\bm{\Phi}^{\dagger}_1\bm{\Phi}_1}.
\end{equation}
Writing $\bm\Phi_1=(\Phi_{1,1},\ldots,\Phi_{1,5})^{\mathsf T}$, the potential-update formulas are
\begin{align}
q_{11}&=q_{01}-2(\lambda_1-\lambda_1^*)\frac{\bm{\Phi}_{1,2}\,\bm{\Phi}_{1,1}^*}{\bm{\Phi}_1^\dagger\bm{\Phi}_1},\\\nonumber
q_{12}&=q_{02}-2(\lambda_1-\lambda_1^*)\frac{\bm{\Phi}_{1,4}\,\bm{\Phi}_{1,1}^*}{\bm{\Phi}_1^\dagger\bm{\Phi}_1}.
\end{align}
For the detailed proof, see Ref.~\cite{32Liming}.

For the construction used here, a single elementary DT step gives an intermediate solution. The first-order ABs are obtained through two successive steps, whereas the SRBs considered in this paper are obtained through four steps.

\subsection{First-order AB solutions}
Combining the above conclusions, we obtain the following specific result for the first-order ABs
\begin{equation}
	\label{q2}
		q_{1}=q_{11}+q_{01}\,\,\, qq_{11},\quad
		q_{2}=q_{12}+q_{02}\,\,\, qq_{12},
\end{equation}
where 
\begin{align*}
	qq_{11}=\frac{-4\,\mathrm{i}\,\lambda_i\,q_{b1}\,q_{b2}}{a_1\,q_{b}},\quad
	qq_{12}=\frac{-4\,\mathrm{i}\,\lambda_i\,q_{b1}\,q_{b3}}{a_2\,q_{b}}.
\end{align*}
The specific expression for $q_{b1}$, $q_{b2}$, $q_{b3}$, $q_{b}$ is as follows
{\small	\begin{align*}
		q_{b1}=&
		-\mathrm{i}a_1^2\sigma\lambda_i\Big[
		D_{-}^{1}(\chi)(e^\tau+e^{-\mathrm{i}\Lambda})
		+F_{-}^{1}(\chi)(e^{-\tau}+e^{\mathrm{i}\Lambda})\\
		&\qquad\qquad+E_{-}^{1}(\chi)(e^{-\tau}+e^{\mathrm{i}\Lambda})\\&\qquad\qquad
		+D_{-}^{1}(\hat{\chi})(e^{-\tau+2\mathrm{i}\Lambda}+e^{\mathrm{i}\Lambda-2\tau})
		\Big]\\
		&-\mathrm{i}a_2^2\sigma\lambda_i\Big[
		D_{-}^{2}(\chi)(e^\tau+e^{-\mathrm{i}\Lambda})
		+F_{-}^{2}(\chi)(e^{-\tau}+e^{\mathrm{i}\Lambda})\\&
		\qquad\qquad+E_{-}^{2}(\chi)(e^{-\tau}+e^{\mathrm{i}\Lambda})\\&\qquad\qquad
		+D_{-}^{2}(\hat{\chi})(e^{-\tau+2\mathrm{i}\Lambda}+e^{\mathrm{i}\Lambda-2\tau})
		\Big]\\
		&-\mathrm{i}a_1^2\sigma\lambda_i\Big[
		D_{+}^{1}(\chi)(e^\tau+e^{-\mathrm{i}\Lambda})
		+F_{+}^{1}(\chi)(e^{-\tau}+e^{\mathrm{i}\Lambda})\\&
		\qquad\qquad+E_{+}^{1}(\chi)(e^{-\tau}+e^{\mathrm{i}\Lambda})\\&\qquad\qquad
		+D_{+}^{1}(\hat{\chi})(e^{-\tau+2\mathrm{i}\Lambda}+e^{\mathrm{i}\Lambda-2\tau})
		\Big]\\
		&-\mathrm{i}a_2^2\sigma\lambda_i\Big[
		D_{+}^{2}(\chi)(e^\tau+e^{-\mathrm{i}\Lambda})
		+F_{+}^{2}(\chi)(e^{-\tau}+e^{\mathrm{i}\Lambda})\\&
		\qquad\qquad+E_{+}^{2}(\chi)(e^{-\tau}+e^{\mathrm{i}\Lambda})\\&\qquad\qquad
		+D_{+}^{2}(\hat{\chi})(e^{-\tau+2\mathrm{i}\Lambda}+e^{\mathrm{i}\Lambda-2\tau})
		\Big]\\\nonumber
		&+\lambda_r\Big[
		B(\chi)(e^\tau+e^{\mathrm{i}\Lambda})
		+C(\chi)(e^{-\tau}+e^{-\mathrm{i}\Lambda})\\&
		\quad\quad+C(\chi^*)(e^{-\tau+2\mathrm{i}\Lambda}+e^{\mathrm{i}\Lambda})
		+B(\hat{\chi})(e^{-\tau}+e^{\mathrm{i}\Lambda-2\tau})
		\Big]\\
		&+\mathrm{i}\lambda_i\Big[
		(B(\chi)-1)(e^\tau+e^{\mathrm{i}\Lambda})
		+(C(\chi)-1)(e^{-\tau}+e^{-\mathrm{i}\Lambda})\\&
		\quad\quad+(C(\chi^*)-1)(e^{-\tau+2\mathrm{i}\Lambda}+e^{\mathrm{i}\Lambda})
		\\&\quad\quad+(B(\hat{\chi})-1)(e^{-\tau}+e^{\mathrm{i}\Lambda-2\tau})
		\Big],
	\end{align*}
	\begin{align*}
		q_{b2}=&
		\mathrm{i}a_1\lambda_i\Big[
		A_{+}^{1}(\chi)(e^\tau+2e^{-\mathrm{i}\Lambda}+e^{-\tau-2\mathrm{i}\Lambda})\\&
		\quad\quad+A_{+}^{1}(\hat{\chi})(2e^{-\tau}+e^{\mathrm{i}\Lambda}+e^{-2\tau-\mathrm{i}\Lambda})
		\Big]\\
		&+\mathrm{i}a_1^3\sigma\lambda_i\Big[
		D_{-}^{1}(\chi^*)(A_{+}^{1}(\chi)e^\tau+A_{+}^{1}(\hat{\chi})e^{\mathrm{i}\Lambda})\\&
		\qquad\qquad+E_{-}^{1}(\chi^*)(A_{+}^{1}(\chi)e^{-\mathrm{i}\Lambda}+A_{+}^{1}(\hat{\chi})e^{-\tau})\\
		&
		\qquad\qquad+F_{-}^{1}(\chi^*)(A_{+}^{1}(\chi)e^{-\mathrm{i}\Lambda}+A_{+}^{1}(\hat{\chi})e^{-\tau})\\&
		\qquad\qquad+D_{-}^{1}({\hat{\chi}}^*)(A_{+}^{1}(\chi)e^{-\tau-2\mathrm{i}\Lambda}
		+A_{+}^{1}(\hat{\chi})e^{-2\tau-\mathrm{i}\Lambda})
		\Big]\\
		&+\mathrm{i}a_1a_2^2\sigma\lambda_i\Big[
		D_{-}^{2}(\chi^*)(A_{+}^{1}(\chi)e^\tau+A_{+}^{1}(\hat{\chi})e^{\mathrm{i}\Lambda})\\&
		\qquad\qquad\quad+E_{-}^{2}(\chi^*)(A_{+}^{1}(\chi)e^{-\mathrm{i}\Lambda}+A_{+}^{1}(\hat{\chi})e^{-\tau})\\
		&\qquad\qquad\quad
		+F_{-}^{2}(\chi^*)(A_{+}^{1}(\chi)e^{-\mathrm{i}\Lambda}+A_{+}^{1}(\hat{\chi})e^{-\tau})\\&
		\qquad\qquad\quad+D_{-}^{2}({\hat{\chi}}^*)(A_{+}^{1}(\chi)e^{-\tau-2\mathrm{i}\Lambda}
		+A_{+}^{1}(\hat{\chi})e^{-2\tau-\mathrm{i}\Lambda})
		\Big]\\
		&+\mathrm{i}a_1a_2^2\sigma\lambda_i\Big[
		D_{+}^{2}(\chi^*)(A_{+}^{1}(\chi)e^\tau+A_{+}^{1}(\hat{\chi})e^{\mathrm{i}\Lambda})\\&
		\qquad\qquad\quad+E_{+}^{2}(\chi^*)(A_{+}^{1}(\chi)e^{-\mathrm{i}\Lambda}+A_{+}^{1}(\hat{\chi})e^{-\tau})\\
		&\qquad\qquad\quad
		+F_{+}^{2}(\chi^*)(A_{+}^{1}(\chi)e^{-\mathrm{i}\Lambda}+A_{+}^{1}(\hat{\chi})e^{-\tau})\\&
		\qquad\qquad\quad+D_{+}^{2}({\hat{\chi}}^*)(A_{+}^{1}(\chi)e^{-\tau-2\mathrm{i}\Lambda}
		+A_{+}^{1}(\hat{\chi})e^{-2\tau-\mathrm{i}\Lambda})
		\Big]\\
		&-a_1\lambda_r\Big[
		B(\chi)(A_{-}^{1}(\chi^*)e^\tau+A_{-}^{1}({\hat{\chi}}^*)e^{-\mathrm{i}\Lambda})\\&
		\qquad\quad+C(\chi)(A_{-}^{1}(\chi^*)e^{-\mathrm{i}\Lambda}+A_{-}^{1}({\hat{\chi}}^*)e^{-\tau-2\mathrm{i}\Lambda})\\
		&\qquad\quad
		+C(\chi^*)(A_{-}^{1}(\chi^*)e^{\mathrm{i}\Lambda}+A_{-}^{1}({\hat{\chi}}^*)e^{-\tau})\\&
		\qquad\quad+B(\hat{\chi})(A_{-}^{1}(\chi^*)e^{-\tau}+A_{-}^{1}({\hat{\chi}}^*)e^{-2\tau-\mathrm{i}\Lambda})
		\Big]\end{align*}
		\begin{align*}
		&+\mathrm{i}a_1\lambda_i\Big[
		(B(\chi)-G_{+}^{1}(\chi))(A_{-}^{1}(\chi^*)e^\tau+A_{-}^{1}({\hat{\chi}}^*)e^{-\mathrm{i}\Lambda})\\&
		\qquad\quad+(C(\chi)-H_{+}^{1}(\chi))(A_{-}^{1}(\chi^*)e^{-\mathrm{i}\Lambda}+A_{-}^{1}({\hat{\chi}}^*)e^{-\tau-2\mathrm{i}\Lambda})\\
		&\qquad\quad
		+(C(\chi^*)-M_{+}^{1}(\chi))(A_{-}^{1}(\chi^*)e^{\mathrm{i}\Lambda}+A_{-}^{1}({\hat{\chi}}^*)e^{-\tau})\\&
		\qquad\quad+(B(\hat{\chi})-N_{+}^{1}(\chi))(A_{-}^{1}(\chi^*)e^{-\tau}+A_{-}^{1}({\hat{\chi}}^*)e^{-2\tau-\mathrm{i}\Lambda})
		\Big],
	\end{align*}
	\begin{align*}
		q_{b3}=&
		\mathrm{i}a_2\lambda_i\Big[
		A_{+}^{2}(\chi)(e^\tau+2e^{-\mathrm{i}\Lambda}+e^{-\tau-2\mathrm{i}\Lambda})\\&
		\quad\quad+A_{+}^{2}(\hat{\chi})(2e^{-\tau}+e^{\mathrm{i}\Lambda}+e^{-2\tau-\mathrm{i}\Lambda})
		\Big]\\
		&+\mathrm{i}a_2a_1^2\sigma\lambda_i\Big[
		D_{-}^{1}(\chi^*)(A_{+}^{2}(\chi)e^\tau+A_{+}^{2}(\hat{\chi})e^{\mathrm{i}\Lambda})\\&
		\qquad\qquad\quad+F_{-}^{1}(\chi^*)(A_{+}^{2}(\chi)e^{-\mathrm{i}\Lambda}+A_{+}^{2}(\hat{\chi})e^{-\tau})\\
		&\qquad\qquad\quad
		+E_{-}^{1}(\chi^*)(A_{+}^{2}(\chi)e^{-\mathrm{i}\Lambda}+A_{+}^{2}(\hat{\chi})e^{-\tau})\\&
		\qquad\qquad\quad+D_{-}^{1}({\hat{\chi}}^*)(A_{+}^{2}(\chi)e^{-\tau-2\mathrm{i}\Lambda}
		+A_{+}^{2}(\hat{\chi})e^{-2\tau-\mathrm{i}\Lambda})
		\Big]\\
		&+\mathrm{i}a_2^3\sigma\lambda_i\Big[
		D_{-}^{2}(\chi^*)(A_{+}^{2}(\chi)e^\tau+A_{+}^{2}(\hat{\chi})e^{\mathrm{i}\Lambda})\\&
		\qquad\qquad+F_{-}^{2}(\chi^*)(A_{+}^{2}(\chi)e^{-\mathrm{i}\Lambda}+A_{+}^{2}(\hat{\chi})e^{-\tau})\\
		&\qquad\qquad
		+E_{-}^{2}(\chi^*)(A_{+}^{2}(\chi)e^{-\mathrm{i}\Lambda}+A_{+}^{2}(\hat{\chi})e^{-\tau})\\&
		\qquad\qquad+D_{-}^{2}({\hat{\chi}}^*)(A_{+}^{2}(\chi)e^{-\tau-2\mathrm{i}\Lambda}
		+A_{+}^{2}(\hat{\chi})e^{-2\tau-\mathrm{i}\Lambda})
		\Big]\\
		&+\mathrm{i}a_2a_1^2\sigma\lambda_i\Big[
		D_{+}^{1}(\chi^*)(A_{+}^{2}(\chi)e^\tau+A_{+}^{2}(\hat{\chi})e^{\mathrm{i}\Lambda})\\&
		\qquad\qquad\quad+F_{+}^{1}(\chi^*)(A_{+}^{2}(\chi)e^{-\mathrm{i}\Lambda}+A_{+}^{2}(\hat{\chi})e^{-\tau})
\\
		&\qquad\qquad\quad
		+E_{+}^{1}(\chi^*)(A_{+}^{2}(\chi)e^{-\mathrm{i}\Lambda}+A_{+}^{2}(\hat{\chi})e^{-\tau})\\&
		\qquad\qquad\quad+D_{+}^{1}({\hat{\chi}}^*)(A_{+}^{2}(\chi)e^{-\tau-2\mathrm{i}\Lambda}
		+A_{+}^{2}(\hat{\chi})e^{-2\tau-\mathrm{i}\Lambda})
		\Big]\\
		&-a_2\lambda_r\Big[
		B(\chi)(A_{-}^{2}(\chi^*)e^\tau+A_{-}^{2}({\hat{\chi}}^*)e^{-\mathrm{i}\Lambda})\\&
		\qquad\qquad+C(\chi)(A_{-}^{2}(\chi^*)e^{-\mathrm{i}\Lambda}+A_{-}^{2}({\hat{\chi}}^*)e^{-\tau-2\mathrm{i}\Lambda})\\
		&\qquad\qquad
		+C(\chi^*)(A_{-}^{2}(\chi^*)e^{\mathrm{i}\Lambda}+A_{-}^{2}({\hat{\chi}}^*)e^{-\tau})\\
		&
		\qquad\qquad+B(\hat{\chi})(A_{-}^{2}(\chi^*)e^{-\tau}+A_{-}^{2}({\hat{\chi}}^*)e^{-2\tau-\mathrm{i}\Lambda})
		\Big]\\
		&+\mathrm{i}a_2\lambda_i\Big[
		(B(\chi)-G_{+}^{2}(\chi))(A_{-}^{2}(\chi^*)e^\tau+A_{-}^{2}({\hat{\chi}}^*)e^{-\mathrm{i}\Lambda})\\&
		\qquad\quad+(C(\chi)-H_{+}^{2}(\chi))(A_{-}^{2}(\chi^*)e^{-\mathrm{i}\Lambda}+A_{-}^{2}({\hat{\chi}}^*)e^{-\tau-2\mathrm{i}\Lambda})\\
		&\qquad\quad
		+(C(\chi^*)-M_{+}^{2}(\chi))(A_{-}^{2}(\chi^*)e^{\mathrm{i}\Lambda}+A_{-}^{2}({\hat{\chi}}^*)e^{-\tau})\\&
		\qquad\quad+(B(\hat{\chi})-N_{+}^{2}(\chi))(A_{-}^{2}(\chi^*)e^{-\tau}+A_{-}^{2}({\hat{\chi}}^*)e^{-2\tau-\mathrm{i}\Lambda})
		\Big],
	\end{align*}
	\begin{align*}
		q_{b4}=&
		\mathrm{i}a_1\lambda_i\Big[
		A_{-}^{1}(\chi)(e^\tau+2e^{-\mathrm{i}\Lambda}+e^{-\tau-2\mathrm{i}\Lambda})\\&
		\quad\quad+A_{-}^{1}(\hat{\chi})(2e^{-\tau}+e^{\mathrm{i}\Lambda}+e^{-2\tau-\mathrm{i}\Lambda})
		\Big]\\
		&+\mathrm{i}a_1a_2^2\sigma\lambda_i\Big[
		D_{-}^{2}(\chi^*)(A_{-}^{1}(\chi)e^\tau+A_{-}^{1}(\hat{\chi})e^{\mathrm{i}\Lambda})\\&
		\qquad\qquad\quad+E_{-}^{2}(\chi^*)(A_{-}^{1}(\chi)e^{-\mathrm{i}\Lambda}+A_{-}^{1}(\hat{\chi})e^{-\tau})\\
		&\qquad\qquad\quad
		+F_{-}^{2}(\chi^*)(A_{-}^{1}(\chi)e^{-\mathrm{i}\Lambda}+A_{-}^{1}(\hat{\chi})e^{-\tau})\\&
		\qquad\qquad\quad+D_{-}^{2}({\hat{\chi}}^*)(A_{-}^{1}(\chi)e^{-\tau-2\mathrm{i}\Lambda}
		+A_{-}^{1}(\hat{\chi})e^{-2\tau-\mathrm{i}\Lambda})
		\Big]\\
		&+\mathrm{i}a_1^3\sigma\lambda_i\Big[
		D_{+}^{1}(\chi^*)(A_{-}^{1}(\chi)e^\tau+A_{-}^{1}(\hat{\chi})e^{\mathrm{i}\Lambda})\\&
		\qquad\qquad+E_{+}^{1}(\chi^*)(A_{-}^{1}(\chi)e^{-\mathrm{i}\Lambda}+A_{-}^{1}(\hat{\chi})e^{-\tau})\\
		&\qquad\qquad
		+F_{+}^{1}(\chi^*)(A_{-}^{1}(\chi)e^{-\mathrm{i}\Lambda}+A_{-}^{1}(\hat{\chi})e^{-\tau})\\&
		\qquad\qquad+D_{+}^{1}({\hat{\chi}}^*)(A_{-}^{1}(\chi)e^{-\tau-2\mathrm{i}\Lambda}
		+A_{-}^{1}(\hat{\chi})e^{-2\tau-\mathrm{i}\Lambda})
		\Big]\end{align*}
		\begin{align*}
		&+\mathrm{i}a_1a_2^2\sigma\lambda_i\Big[
		D_{+}^{2}(\chi^*)(A_{-}^{1}(\chi)e^\tau+A_{-}^{1}(\hat{\chi})e^{\mathrm{i}\Lambda})\\&
		\qquad\qquad\quad+E_{+}^{2}(\chi^*)(A_{-}^{1}(\chi)e^{-\mathrm{i}\Lambda}+A_{-}^{1}(\hat{\chi})e^{-\tau})\\
		&\qquad\qquad\quad
		+F_{+}^{2}(\chi^*)(A_{-}^{1}(\chi)e^{-\mathrm{i}\Lambda}+A_{-}^{1}(\hat{\chi})e^{-\tau})\\&
		\qquad\qquad\quad+D_{+}^{2}({\hat{\chi}}^*)(A_{-}^{1}(\chi)e^{-\tau-2\mathrm{i}\Lambda}
		+A_{-}^{1}(\hat{\chi})e^{-2\tau-\mathrm{i}\Lambda})
		\Big]\\
		&-a_1\lambda_r\Big[
		B(\chi)(A_{+}^{1}(\chi^*)e^\tau+A_{+}^{1}({\hat{\chi}}^*)e^{-\mathrm{i}\Lambda})\\&
		\qquad\quad+C(\chi)(A_{+}^{1}(\chi^*)e^{-\mathrm{i}\Lambda}+A_{+}^{1}({\hat{\chi}}^*)e^{-\tau-2\mathrm{i}\Lambda})\\
		&\qquad\quad
		+C(\chi^*)(A_{+}^{1}(\chi^*)e^{\mathrm{i}\Lambda}+A_{+}^{1}({\hat{\chi}}^*)e^{-\tau})\\&
		\qquad\quad+B(\hat{\chi})(A_{+}^{1}(\chi^*)e^{-\tau}+A_{+}^{1}({\hat{\chi}}^*)e^{-2\tau-\mathrm{i}\Lambda})
		\Big]\\
		&+\mathrm{i}a_1\lambda_i\Big[
		(B(\chi)-G_{-}^{1}(\chi))(A_{+}^{1}(\chi^*)e^\tau+A_{+}^{1}({\hat{\chi}}^*)e^{-\mathrm{i}\Lambda})\\&
		\qquad\quad+(C(\chi)-H_{-}^{1}(\chi))(A_{+}^{1}(\chi^*)e^{-\mathrm{i}\Lambda}+A_{+}^{1}({\hat{\chi}}^*)e^{-\tau-2\mathrm{i}\Lambda})\\
		&\qquad\quad
		+(C(\chi^*)-M_{-}^{1}(\chi))(A_{+}^{1}(\chi^*)e^{\mathrm{i}\Lambda}+A_{+}^{1}({\hat{\chi}}^*)e^{-\tau})\\&
		\qquad\quad+(B(\hat{\chi})-N_{-}^{1}(\chi))(A_{+}^{1}(\chi^*)e^{-\tau}+A_{+}^{1}({\hat{\chi}}^*)e^{-2\tau-\mathrm{i}\Lambda})
		\Big],
	\end{align*}
	\begin{align*}
		q_{b5}=&
		\mathrm{i}a_2\lambda_i\Big[
		A_{-}^{2}(\chi)(e^\tau+2e^{-\mathrm{i}\Lambda}+e^{-\tau-2\mathrm{i}\Lambda})\\&
		\quad\quad+A_{-}^{2}(\hat{\chi})(2e^{-\tau}+e^{\mathrm{i}\Lambda}+e^{-2\tau-\mathrm{i}\Lambda})
		\Big]\\
		&+\mathrm{i}a_2a_1^2\sigma\lambda_i\Big[
		D_{-}^{1}(\chi^*)(A_{-}^{2}(\chi)e^\tau+A_{-}^{2}(\hat{\chi})e^{\mathrm{i}\Lambda})\\&
		\qquad\qquad\quad+F_{-}^{1}(\chi^*)(A_{-}^{2}(\chi)e^{-\mathrm{i}\Lambda}+A_{-}^{2}(\hat{\chi})e^{-\tau})\\
		&\qquad\qquad\quad
		+E_{-}^{1}(\chi^*)(A_{-}^{2}(\chi)e^{-\mathrm{i}\Lambda}+A_{-}^{2}(\hat{\chi})e^{-\tau})\\&
		\qquad\qquad\quad+D_{-}^{1}({\hat{\chi}}^*)(A_{-}^{2}(\chi)e^{-\tau-2\mathrm{i}\Lambda}
		+A_{-}^{2}(\hat{\chi})e^{-2\tau-\mathrm{i}\Lambda})
		\Big]\\
		&+\mathrm{i}a_1^2a_2\sigma\lambda_i\Big[
		D_{+}^{1}(\chi^*)(A_{-}^{2}(\chi)e^\tau+A_{-}^{2}(\hat{\chi})e^{\mathrm{i}\Lambda})\\&
		\qquad\qquad\quad+F_{+}^{1}(\chi^*)(A_{-}^{2}(\chi)e^{-\mathrm{i}\Lambda}+A_{-}^{2}(\hat{\chi})e^{-\tau})\\
		&\qquad\qquad\quad
		+E_{+}^{1}(\chi^*)(A_{-}^{2}(\chi)e^{-\mathrm{i}\Lambda}+A_{-}^{2}(\hat{\chi})e^{-\tau})\\&
		\qquad\qquad\quad+D_{+}^{1}({\hat{\chi}}^*)(A_{-}^{2}(\chi)e^{-\tau-2\mathrm{i}\Lambda}
		+A_{-}^{2}(\hat{\chi})e^{-2\tau-\mathrm{i}\Lambda})
		\Big]\\
		&+\mathrm{i}a_2^3\sigma\lambda_i\Big[
		D_{+}^{2}(\chi^*)(A_{-}^{2}(\chi)e^\tau+A_{-}^{2}(\hat{\chi})e^{\mathrm{i}\Lambda})\\&
		\qquad\qquad+F_{+}^{2}(\chi^*)(A_{-}^{2}(\chi)e^{-\mathrm{i}\Lambda}+A_{-}^{2}(\hat{\chi})e^{-\tau})\\
		&\qquad\qquad
		+E_{+}^{2}(\chi^*)(A_{-}^{2}(\chi)e^{-\mathrm{i}\Lambda}+A_{-}^{2}(\hat{\chi})e^{-\tau})\\&
		\qquad\qquad+D_{+}^{2}({\hat{\chi}}^*)(A_{-}^{2}(\chi)e^{-\tau-2\mathrm{i}\Lambda}
		+A_{-}^{2}(\hat{\chi})e^{-2\tau-\mathrm{i}\Lambda})
		\Big]\\
		&-a_2\lambda_r\Big[
		B(\chi)(A_{+}^{2}(\chi^*)e^\tau+A_{+}^{2}({\hat{\chi}}^*)e^{-\mathrm{i}\Lambda})\\&
		\qquad\quad+C(\chi)(A_{+}^{2}(\chi^*)e^{-\mathrm{i}\Lambda}+A_{+}^{2}({\hat{\chi}}^*)e^{-\tau-2\mathrm{i}\Lambda})\\
		&\qquad\quad
		+C(\chi^*)(A_{+}^{2}(\chi^*)e^{\mathrm{i}\Lambda}+A_{+}^{2}({\hat{\chi}}^*)e^{-\tau})\\&
		\qquad\quad+B(\hat{\chi})(A_{+}^{2}(\chi^*)e^{-\tau}+A_{+}^{2}({\hat{\chi}}^*)e^{-2\tau-\mathrm{i}\Lambda})
		\Big]\\
		&+\mathrm{i}a_2\lambda_i\Big[
		(B(\chi)-G_{-}^{2}(\chi))(A_{+}^{2}(\chi^*)e^\tau+A_{+}^{2}({\hat{\chi}}^*)e^{-\mathrm{i}\Lambda})\\&
		\qquad\quad+(C(\chi)-H_{-}^{2}(\chi))(A_{+}^{2}(\chi^*)e^{-\mathrm{i}\Lambda}+A_{+}^{2}({\hat{\chi}}^*)e^{-\tau-2\mathrm{i}\Lambda})\\
		&\qquad\quad
		+(C(\chi^*)-M_{-}^{2}(\chi))(A_{+}^{2}(\chi^*)e^{\mathrm{i}\Lambda}+A_{+}^{2}({\hat{\chi}}^*)e^{-\tau})\\&
		\qquad\quad+(B(\hat{\chi})-N_{-}^{2}(\chi))(A_{+}^{2}(\chi^*)e^{-\tau}+A_{+}^{2}({\hat{\chi}}^*)e^{-2\tau-\mathrm{i}\Lambda})
		\Big],
	\end{align*}
}
	where 
	{\small\begin{align*}
		D_{\pm}^{(i)}(\chi)&=\frac1{(-\chi\pm b_i)(\chi\pm b_i)},\\ E_{\pm}^{(i)}(\chi)&=\frac1{(-\chi\pm b_i)(\hat{\chi}\pm b_i)},\\
		F_{\pm}^{(i)}(\chi)&=\frac1{(\chi\pm b_i)(-\hat{\chi}\pm b_i)},\\ G_{\pm}^{(i)}(\chi)&=\frac{a_i^2\sigma}{(\chi^*\pm b_i)(\chi\pm b_i)},\\
		H_{\pm}^{(i)}(\chi)&=\frac{a_i^2\sigma}{(\hat{\chi}^*\pm b_i)(\chi\pm b_i)},\\ M_{\pm}^{(i)}(\chi)&=\frac{a_i^2\sigma}{(\chi\pm b_i)(\hat{\chi}\pm b_i)},\\
		N_{\pm}^{(i)}(\chi)&=\frac{a_i^2\sigma}{(\hat{\chi}^*\pm b_i)(\hat{\chi}\pm b_i)},
	\end{align*}}
and $q_{b}$ is
\begin{equation*}
	q_{b}=q_{b1}\,q_{b1}^*+q_{b2}\,q_{b2}^*+q_{b3}\,q_{b3}^*+q_{b4}\,q_{b4}^*+q_{b5}\,q_{b5}^*.
\end{equation*}

\section{Background Linearization and Growing Modes}
\subsection{Perturbation equations}
We consider the plane-wave background $q_{0j}$ in Eq.  \eqref{beijingjie}, and set $\rho_0=a_1^2+a_2^2$. Introduce the relative perturbation $q_j=q_{0j}(1+u_j)$, where $u_j=r_j+\mathrm{i}h_j$, and define $S=a_1^2r_1+a_2^2r_2$. Using $\rho=\rho_0+2S+O(|u_1|^2+|u_2|^2)$, canceling the background terms, and retaining only terms linear in the perturbations yields

\begin{equation}u_{j,t}+u_{j,xxx}+3\mathrm{i}b_j u_{j,xx}+(6\rho_0-3b_j^2)u_{j,x}+12\mathrm{i}b_jS+6S_x=0.\end{equation}
Separating the real and imaginary parts gives

\begin{align}&r_{j,t}+r_{j,xxx}-3b_jh_{j,xx}+(6\rho_0-3b_j^2)r_{j,x}+6S_x=0,\\\nonumber
	&h_{j,t}+h_{j,xxx}+3b_jr_{j,xx}+(6\rho_0-3b_j^2)h_{j,x}+12b_jS=0.\end{align}
\subsection{Fourier-mode matrix}
For the positive-wavenumber component of $\mathbf{w}=(r_1,h_1,r_2,h_2)^{\mathsf{T}}$, the operators $\partial_x,\partial_x^2,\partial_x^3$ correspond to $\mathrm{i}k,-k^2,-\mathrm{i}k^3$, respectively. Hence,

{\small\begin{align}
&\partial_t\widehat{\mathbf{w}}=\mathbf{M}(k)\widehat{\mathbf{w}},\qquad D_j=\mathrm{i}[k^3+(3b_j^2-6\rho_0)k],\\\nonumber
&\mathbf{M}(k)=\begin{bmatrix}D_1-6\mathrm{i}ka_1^2&-3b_1k^2&-6\mathrm{i}ka_2^2&0\\3b_1k^2-12b_1a_1^2&D_1&-12b_1a_2^2&0\\-6\mathrm{i}ka_1^2&0&D_2-6\mathrm{i}ka_2^2&-3b_2k^2\\-12b_2a_1^2&0&3b_2k^2-12b_2a_2^2&D_2
\end{bmatrix}.
\end{align}}
Write $\mathbf M(k)\mathbf N=\mathbf N\mathbf E$, where $\mathbf N=(\mathbf v_1,\ldots,\mathbf v_4)$ is assumed to be invertible and $\mathbf E=\operatorname{diag}(s_1,\ldots,s_4)$. The target growing mode is the $\ell$th column, with $s=\mathbf E_{\ell\ell}=\Gamma+\mathrm{i}\nu$ and $\Gamma>0$. This modal matrix is distinct from the temporal matrix of the Lax pair. For the AB (case 1) and AB (case 2) branches used here, with $\chi_2-\chi_1=k$, one can verify $s=\mathrm{i}(N_2-N_1)$, where $N_1$ and $N_2$ are defined in Eq.  \eqref{NX}. The common term $2(b_1^2+b_2^2)\lambda_1$ cancels in their difference. For other branches, the wavenumber sign, conjugation relations, and growth direction must be checked; a root index alone does not determine the target mode.

\section{Modal Coefficients and the Two-Branch Correction}
\subsection{Initial and analytical tail coefficients}

We use the Fourier convention in Eq. \eqref{w} throughout, and write $\widehat{\mathbf w}_0=\widehat{\mathbf w}(k,0)$, with $k=\omega>0$. For the initial condition in Eq.  \eqref{AB} of the main text, the positive-wavenumber Fourier coefficient and the target modal coefficient are
\begin{equation*}
	\widehat{\mathbf w}_0
	=\frac{\epsilon}{2}
	(\cos\phi,\sin\phi,0,0)^{\mathsf T},
	\qquad
	c_0=[\mathbf N^{-1}\widehat{\mathbf w}_0]_\ell.
\end{equation*}
The factor $1/2$ arises from the positive- and negative-wavenumber decomposition of the cosine. The notation $[\cdot]_\ell$ selects the $\ell$th entry. This is a decomposition into modal coordinates. When the eigenvectors are nonorthogonal, the dual projection defined by the inverse matrix cannot be replaced by an ordinary Euclidean inner product.

Set the internal position parameters of the reference DT solution to $x_{0}=t_{0}=0$. Remove the carrier and the constant incoming-background phase, and construct the four-dimensional perturbation $\mathbf{w}_{\mathrm{AB}}$ using the same convention. Define

\begin{equation}\label{w}
	\widehat{\mathbf{w}}_{\mathrm{AB}}(k,t)=\frac{1}{P}\int_0^P\mathbf{w}_{\mathrm{AB}}(x,t)e^{-\mathrm{i}kx}\,dx,\quad P=2\pi/k,\end{equation}
\begin{equation}
	\label{cC}
	c_{\mathrm{AB}}(t)=[\mathbf{N}^{-1}\widehat{\mathbf{w}}_{\mathrm{AB}}(k,t)]_\ell,\quad C=\lim_{t\to-\infty}e^{-st}c_{\mathrm{AB}}(t).\end{equation}
Equation \eqref{cC} uses $c_{\mathrm{AB}}(t)=Ce^{st}+o(e^{\Gamma t})$. In the numerical implementation, Eq. \eqref{w} is approximated using 128 points over one period, and $C(T)=e^{-sT}c_{\mathrm{AB}}(T)$ is compared at $T_1=-9/\Gamma$ and $T_2=-12/\Gamma$. The incoming background is approximated by the carrier-removed solution at the earlier time $-32/\Gamma$. Agreement between the two coefficient estimates supports the stability of the asymptotic coefficient extraction.

The coefficients $c_0$ and $C$ must use the same modal matrix and incoming-background convention. Multiplying the target eigenvector by a nonzero constant inversely rescales both coefficients, leaving $C/c_0$ and Eq. \eqref{x0t0} of the main text unchanged. Numerically, linear systems should be solved rather than explicitly forming the inverse matrix.

\subsection{Transmission factors and shift corrections for ABs (case 3)}

We use the elementary DT in Appendix A to calculate the influence of the earlier event on the later branch. Let $\mathbf a(\chi)$ denote the column of the carrier-gauged spectral matrix $\bm Q_1$ associated with $\chi$, normalized to have unit first entry. For the two active spectral quantities $\chi_1,\chi_2$ of the later branch, write $\mathbf a_a=\mathbf a(\chi_a)$, $a=1,2$.

Denote the two DT parameters of the earlier branch by $\lambda_{f,1}$ and
$\lambda_{f,2}=-\lambda_{f,1}^*$. Let $\Pi^\pm$ and $\widetilde\Pi^{\,\pm}$ denote the carrier-gauged limiting projectors of its first and second steps as $t\to\pm\infty$, respectively. The second-step projector is constructed from the spectral vector transformed by the first step. We write $D(\mu;\lambda,\Pi)$ for the elementary DT
matrix of Appendix A, evaluated at $\mu$ with DT parameter $\lambda$ and projector $\Pi$.

For an exponential $e^{\mathrm{i}(\chi x+Nt)}$, dominance at fixed $x$ is determined by the largest $-\Im N$ as $t\to+\infty$ and the smallest $-\Im N$ as $t\to-\infty$. Within each DT step, the common term $2(b_1^2+b_2^2)\lambda$ does not affect this ordering,
so $N=\chi^3-6\rho_0\chi$ may be used for this comparison. Only exponential terms with nonzero coefficients in the chosen spectral vectors are included when determining the dominant terms.

Let $\lambda_s$ be the spectral parameter of the later branch. The asymptotic two-step DT matrices, expressed in the carrier-removed frame, are
\begin{equation*}
	T_\pm=
	D(\lambda_s;\lambda_{f,2},\widetilde{\Pi}^{\,\pm})
	D(\lambda_s;\lambda_{f,1},\Pi^\pm).
\end{equation*}
Define
\begin{equation*}
	A_a^\pm=[T_\pm\mathbf a_a]_1,
	\qquad a=1,2,
\end{equation*}
where $[\cdot]_1$ selects the first vector entry. For the growing-mode convention used for the later branch in ABs (case 3), the relative multipliers and the transmission factor are
\begin{equation*}
	\mu_\pm=\frac{A_2^\pm}{A_1^\pm},
	\qquad
	\mathcal T=\frac{\mu_+}{\mu_-}.
\end{equation*}

Applying the potential-update formula of Appendix A in these limits gives the constant carrier-removed backgrounds
\begin{equation*}
	B_j^\pm=
	a_j
	-2(\lambda_{f,1}-\lambda_{f,1}^*)
	(\Pi^\pm)_{2j,1}
	-2(\lambda_{f,2}-\lambda_{f,2}^*)
	(\widetilde{\Pi}^{\,\pm})_{2j,1},
\end{equation*}
where $ j=1,2.$
Set $z_j=B_j^+/B_j^-$, with $|z_j|=1$, and define
\begin{equation*}
	R=\operatorname{diag}(\mathcal R_1,\mathcal R_2),
	\qquad
	\mathcal R_j=
	\begin{pmatrix}
		\Re z_j&-\Im z_j\\
		\Im z_j&\Re z_j
	\end{pmatrix}.
\end{equation*}
Here, $\mathbf N$, $\mathbf v_\ell$, $\Gamma$, $\nu$, and $c_0$ refer to the target mode of the later branch. The background-phase projection and total correction factors are
\begin{equation}
	\label{HH}
	\mathcal P=
	[\mathbf N^{-1}R\mathbf v_\ell]_\ell,
	\qquad
	\mathcal H=\mathcal T\mathcal P.
\end{equation}
The corrected modal coefficient is therefore $\widetilde c_0=\mathcal Hc_0$. Substitution into Eq. \eqref{x0t0} gives
\begin{equation*}
	\Delta t_0=-\frac{\ln|\mathcal H|}{\Gamma},
	\qquad
	\Delta x_0=
	\frac{-\arg\mathcal H-\nu\Delta t_0}{k}
	\quad(\mathrm{mod}\ P).
\end{equation*}
Thus, $t_0^{\mathrm{corr}}=t_0+\Delta t_0$ and $x_0^{\mathrm{corr}}=x_0+\Delta x_0$. 


\bibliography{reference}
\end{document}